\pdfoutput=1
\documentclass[11pt,a4paper]{article}

\usepackage[utf8]{inputenc}
\usepackage[T1]{fontenc}
\usepackage{lmodern}
\usepackage{amsmath,amssymb,amsfonts,amsthm}
\usepackage{graphicx}
\usepackage{booktabs}
\usepackage[margin=1in]{geometry}
\usepackage{enumitem}
\usepackage{microtype}
\usepackage{xcolor}
\usepackage[section]{placeins}
\usepackage{bm}
\usepackage{url}
\usepackage[numbers,sort&compress]{natbib}
\usepackage{hyperref}

\hypersetup{
    colorlinks=true,
    linkcolor=blue!60!black,
    citecolor=blue!60!black,
    urlcolor=blue!60!black,
    pdftitle={Control Confounding and Accuracy--Cost Trade-offs in Matrix Product State Simulation of Classically Trained IQP Generative Models}
}

\newtheorem{proposition}{Proposition}

\newcommand{\PoneQualEightOracleTVMean}{0.043} 
\newcommand{\PoneQualEightOracleTVSD}{0.009} 
\newcommand{\PoneQualEightOracleTV}{\PoneQualEightOracleTVMean \pm \PoneQualEightOracleTVSD} 
\newcommand{\PoneQualEightOracleMMD}{1.14} 
\newcommand{\PoneQualEightOracleMAE}{0.031} 
\newcommand{\PoneQualEightAllToAllTVMean}{0.065} 
\newcommand{\PoneQualEightAllToAllTVSD}{0.009} 
\newcommand{\PoneQualEightAllToAllTV}{\PoneQualEightAllToAllTVMean \pm \PoneQualEightAllToAllTVSD} 
\newcommand{\PoneQualEightAllToAllMMD}{1.27} 
\newcommand{\PoneQualEightAllToAllMAE}{0.036} 
\newcommand{\PoneQualEightEmpTVMean}{0.112} 
\newcommand{\PoneQualEightEmpTVSD}{0.013} 
\newcommand{\PoneQualEightEmpTV}{\PoneQualEightEmpTVMean \pm \PoneQualEightEmpTVSD} 
\newcommand{\PoneQualEightEmpMMD}{1.34} 
\newcommand{\PoneQualEightEmpMAE}{0.036} 
\newcommand{\PoneQualEightUnifTVMean}{0.550} 
\newcommand{\PoneQualEightUnifTVSD}{0.047} 
\newcommand{\PoneQualEightUnifTV}{\PoneQualEightUnifTVMean \pm \PoneQualEightUnifTVSD} 
\newcommand{\PoneQualEightUnifMMD}{39.11} 
\newcommand{\PoneQualEightUnifMAE}{0.350} 
\newcommand{\PoneQualEightTrainedTVMean}{0.109} 
\newcommand{\PoneQualEightTrainedTVSD}{0.012} 
\newcommand{\PoneQualEightTrainedTV}{\PoneQualEightTrainedTVMean \pm \PoneQualEightTrainedTVSD} 
\newcommand{\PoneQualEightTrainedMMD}{1.33} 
\newcommand{\PoneQualEightTrainedMAE}{0.035} 
\newcommand{\PoneQualEightStratTVMean}{0.367} 
\newcommand{\PoneQualEightStratTVSD}{0.053} 
\newcommand{\PoneQualEightStratTV}{\PoneQualEightStratTVMean \pm \PoneQualEightStratTVSD} 
\newcommand{\PoneQualEightStratMMD}{7.15} 
\newcommand{\PoneQualEightStratMAE}{0.124} 
\newcommand{\PoneQualEightGlobalTVMean}{0.639} 
\newcommand{\PoneQualEightGlobalTVSD}{0.044} 
\newcommand{\PoneQualEightGlobalTV}{\PoneQualEightGlobalTVMean \pm \PoneQualEightGlobalTVSD} 
\newcommand{\PoneQualEightGlobalMMD}{42.46} 
\newcommand{\PoneQualEightGlobalMAE}{0.349} 
\newcommand{\PoneQualEightInitTVMean}{0.699} 
\newcommand{\PoneQualEightInitTVSD}{0.035} 
\newcommand{\PoneQualEightInitTV}{\PoneQualEightInitTVMean \pm \PoneQualEightInitTVSD} 
\newcommand{\PoneQualEightInitMMD}{37.93} 
\newcommand{\PoneQualEightInitMAE}{0.342} 
\newcommand{\PoneQualEightShufTwoTVMean}{0.200} 
\newcommand{\PoneQualEightShufTwoTVSD}{0.035} 
\newcommand{\PoneQualEightShufTwoTV}{\PoneQualEightShufTwoTVMean \pm \PoneQualEightShufTwoTVSD} 
\newcommand{\PoneQualEightShufTwoMMD}{2.43} 
\newcommand{\PoneQualEightShufTwoMAE}{0.061} 
\newcommand{\PoneQualEightShufThreeFourTVMean}{0.330} 
\newcommand{\PoneQualEightShufThreeFourTVSD}{0.046} 
\newcommand{\PoneQualEightShufThreeFourTV}{\PoneQualEightShufThreeFourTVMean \pm \PoneQualEightShufThreeFourTVSD} 
\newcommand{\PoneQualEightShufThreeFourMMD}{5.74} 
\newcommand{\PoneQualEightShufThreeFourMAE}{0.107} 
\newcommand{\PoneQualTwelveOracleTVMean}{0.052} 
\newcommand{\PoneQualTwelveOracleTVSD}{0.008} 
\newcommand{\PoneQualTwelveOracleTV}{\PoneQualTwelveOracleTVMean \pm \PoneQualTwelveOracleTVSD} 
\newcommand{\PoneQualTwelveOracleMMD}{0.96} 
\newcommand{\PoneQualTwelveOracleMAE}{0.029} 
\newcommand{\PoneQualTwelveAllToAllTVMean}{0.081} 
\newcommand{\PoneQualTwelveAllToAllTVSD}{0.008} 
\newcommand{\PoneQualTwelveAllToAllTV}{\PoneQualTwelveAllToAllTVMean \pm \PoneQualTwelveAllToAllTVSD} 
\newcommand{\PoneQualTwelveAllToAllMMD}{1.01} 
\newcommand{\PoneQualTwelveAllToAllMAE}{0.031} 
\newcommand{\PoneQualTwelveEmpTVMean}{0.266} 
\newcommand{\PoneQualTwelveEmpTVSD}{0.052} 
\newcommand{\PoneQualTwelveEmpTV}{\PoneQualTwelveEmpTVMean \pm \PoneQualTwelveEmpTVSD} 
\newcommand{\PoneQualTwelveEmpMMD}{1.15} 
\newcommand{\PoneQualTwelveEmpMAE}{0.031} 
\newcommand{\PoneQualTwelveUnifTVMean}{0.714} 
\newcommand{\PoneQualTwelveUnifTVSD}{0.065} 
\newcommand{\PoneQualTwelveUnifTV}{\PoneQualTwelveUnifTVMean \pm \PoneQualTwelveUnifTVSD} 
\newcommand{\PoneQualTwelveUnifMMD}{58.96} 
\newcommand{\PoneQualTwelveUnifMAE}{0.442} 
\newcommand{\PoneQualTwelveTrainedTVMean}{0.197} 
\newcommand{\PoneQualTwelveTrainedTVSD}{0.033} 
\newcommand{\PoneQualTwelveTrainedTV}{\PoneQualTwelveTrainedTVMean \pm \PoneQualTwelveTrainedTVSD} 
\newcommand{\PoneQualTwelveTrainedMMD}{1.13} 
\newcommand{\PoneQualTwelveTrainedMAE}{0.033} 
\newcommand{\PoneQualTwelveStratTVMean}{0.500} 
\newcommand{\PoneQualTwelveStratTVSD}{0.093} 
\newcommand{\PoneQualTwelveStratTV}{\PoneQualTwelveStratTVMean \pm \PoneQualTwelveStratTVSD} 
\newcommand{\PoneQualTwelveStratMMD}{11.39} 
\newcommand{\PoneQualTwelveStratMAE}{0.164} 
\newcommand{\PoneQualTwelveGlobalTVMean}{0.758} 
\newcommand{\PoneQualTwelveGlobalTVSD}{0.049} 
\newcommand{\PoneQualTwelveGlobalTV}{\PoneQualTwelveGlobalTVMean \pm \PoneQualTwelveGlobalTVSD} 
\newcommand{\PoneQualTwelveGlobalMMD}{58.97} 
\newcommand{\PoneQualTwelveGlobalMAE}{0.442} 
\newcommand{\PoneQualTwelveInitTVMean}{0.789} 
\newcommand{\PoneQualTwelveInitTVSD}{0.040} 
\newcommand{\PoneQualTwelveInitTV}{\PoneQualTwelveInitTVMean \pm \PoneQualTwelveInitTVSD} 
\newcommand{\PoneQualTwelveInitMMD}{56.37} 
\newcommand{\PoneQualTwelveInitMAE}{0.427} 
\newcommand{\PoneQualTwelveShufTwoTVMean}{0.247} 
\newcommand{\PoneQualTwelveShufTwoTVSD}{0.051} 
\newcommand{\PoneQualTwelveShufTwoTV}{\PoneQualTwelveShufTwoTVMean \pm \PoneQualTwelveShufTwoTVSD} 
\newcommand{\PoneQualTwelveShufTwoMMD}{1.69} 
\newcommand{\PoneQualTwelveShufTwoMAE}{0.050} 
\newcommand{\PoneQualTwelveShufThreeFourTVMean}{0.457} 
\newcommand{\PoneQualTwelveShufThreeFourTVSD}{0.109} 
\newcommand{\PoneQualTwelveShufThreeFourTV}{\PoneQualTwelveShufThreeFourTVMean \pm \PoneQualTwelveShufThreeFourTVSD} 
\newcommand{\PoneQualTwelveShufThreeFourMMD}{10.16} 
\newcommand{\PoneQualTwelveShufThreeFourMAE}{0.154} 
\newcommand{\PoneQualSixteenOracleTVMean}{0.068} 
\newcommand{\PoneQualSixteenOracleTVSD}{0.012} 
\newcommand{\PoneQualSixteenOracleTV}{\PoneQualSixteenOracleTVMean \pm \PoneQualSixteenOracleTVSD} 
\newcommand{\PoneQualSixteenOracleMMD}{0.95} 
\newcommand{\PoneQualSixteenOracleMAE}{0.026} 
\newcommand{\PoneQualSixteenAllToAllTVMean}{0.126} 
\newcommand{\PoneQualSixteenAllToAllTVSD}{0.007} 
\newcommand{\PoneQualSixteenAllToAllTV}{\PoneQualSixteenAllToAllTVMean \pm \PoneQualSixteenAllToAllTVSD} 
\newcommand{\PoneQualSixteenAllToAllMMD}{1.05} 
\newcommand{\PoneQualSixteenAllToAllMAE}{0.031} 
\newcommand{\PoneQualSixteenEmpTVMean}{0.538} 
\newcommand{\PoneQualSixteenEmpTVSD}{0.093} 
\newcommand{\PoneQualSixteenEmpTV}{\PoneQualSixteenEmpTVMean \pm \PoneQualSixteenEmpTVSD} 
\newcommand{\PoneQualSixteenEmpMMD}{1.25} 
\newcommand{\PoneQualSixteenEmpMAE}{0.031} 
\newcommand{\PoneQualSixteenUnifTVMean}{0.755} 
\newcommand{\PoneQualSixteenUnifTVSD}{0.052} 
\newcommand{\PoneQualSixteenUnifTV}{\PoneQualSixteenUnifTVMean \pm \PoneQualSixteenUnifTVSD} 
\newcommand{\PoneQualSixteenUnifMMD}{34.19} 
\newcommand{\PoneQualSixteenUnifMAE}{0.357} 
\newcommand{\PoneQualSixteenTrainedTVMean}{0.306} 
\newcommand{\PoneQualSixteenTrainedTVSD}{0.032} 
\newcommand{\PoneQualSixteenTrainedTV}{\PoneQualSixteenTrainedTVMean \pm \PoneQualSixteenTrainedTVSD} 
\newcommand{\PoneQualSixteenTrainedMMD}{1.16} 
\newcommand{\PoneQualSixteenTrainedMAE}{0.033} 
\newcommand{\PoneQualSixteenStratTVMean}{0.592} 
\newcommand{\PoneQualSixteenStratTVSD}{0.056} 
\newcommand{\PoneQualSixteenStratTV}{\PoneQualSixteenStratTVMean \pm \PoneQualSixteenStratTVSD} 
\newcommand{\PoneQualSixteenStratMMD}{7.02} 
\newcommand{\PoneQualSixteenStratMAE}{0.128} 
\newcommand{\PoneQualSixteenGlobalTVMean}{0.794} 
\newcommand{\PoneQualSixteenGlobalTVSD}{0.043} 
\newcommand{\PoneQualSixteenGlobalTV}{\PoneQualSixteenGlobalTVMean \pm \PoneQualSixteenGlobalTVSD} 
\newcommand{\PoneQualSixteenGlobalMMD}{34.20} 
\newcommand{\PoneQualSixteenGlobalMAE}{0.357} 
\newcommand{\PoneQualSixteenInitTVMean}{0.817} 
\newcommand{\PoneQualSixteenInitTVSD}{0.032} 
\newcommand{\PoneQualSixteenInitTV}{\PoneQualSixteenInitTVMean \pm \PoneQualSixteenInitTVSD} 
\newcommand{\PoneQualSixteenInitMMD}{32.27} 
\newcommand{\PoneQualSixteenInitMAE}{0.342} 
\newcommand{\PoneQualSixteenShufTwoTVMean}{0.381} 
\newcommand{\PoneQualSixteenShufTwoTVSD}{0.043} 
\newcommand{\PoneQualSixteenShufTwoTV}{\PoneQualSixteenShufTwoTVMean \pm \PoneQualSixteenShufTwoTVSD} 
\newcommand{\PoneQualSixteenShufTwoMMD}{1.86} 
\newcommand{\PoneQualSixteenShufTwoMAE}{0.051} 
\newcommand{\PoneQualSixteenShufThreeFourTVMean}{0.522} 
\newcommand{\PoneQualSixteenShufThreeFourTVSD}{0.072} 
\newcommand{\PoneQualSixteenShufThreeFourTV}{\PoneQualSixteenShufThreeFourTVMean \pm \PoneQualSixteenShufThreeFourTVSD} 
\newcommand{\PoneQualSixteenShufThreeFourMMD}{5.33} 
\newcommand{\PoneQualSixteenShufThreeFourMAE}{0.110} 
\newcommand{\PoneQualEightQuotTVMean}{0.388} 
\newcommand{\PoneQualEightQuotTVSD}{0.043} 
\newcommand{\PoneQualEightQuotTV}{\PoneQualEightQuotTVMean \pm \PoneQualEightQuotTVSD} 
\newcommand{\PoneQualEightQuotMMD}{8.15} 
\newcommand{\PoneQualEightQuotMAE}{0.129} 
\newcommand{\PoneTrainStepsMin}{1600} 
\newcommand{\PoneTrainStepsMax}{3150} 
\newcommand{\PoneRGMOverall}{0.995} 
\newcommand{\PoneTOSTMaxControlP}{3.56 \times 10^{-6}} 
\newcommand{\PoneStrictOrderSeeds}{34} 
\newcommand{\PoneStrictOrderTotal}{35} 
\newcommand{\PoneDenseEightInitSvNMean}{1.05} 
\newcommand{\PoneDenseEightInitSvNSD}{0.01} 
\newcommand{\PoneDenseEightInitSvN}{\PoneDenseEightInitSvNMean \pm \PoneDenseEightInitSvNSD} 
\newcommand{\PoneDenseEightInitChiTVMean}{4.0} 
\newcommand{\PoneDenseEightInitChiTVSD}{0.0} 
\newcommand{\PoneDenseEightInitChiTV}{\PoneDenseEightInitChiTVMean \pm \PoneDenseEightInitChiTVSD} 
\newcommand{\PoneDenseEightInitChiFidMean}{4.0} 
\newcommand{\PoneDenseEightInitChiFidSD}{0.0} 
\newcommand{\PoneDenseEightInitChiFid}{\PoneDenseEightInitChiFidMean \pm \PoneDenseEightInitChiFidSD} 
\newcommand{\PoneDenseEightInitDirTV}{0.0023} 
\newcommand{\PoneDenseEightInitGateTV}{0.0038} 
\newcommand{\PoneDenseEightInitQual}{10} 
\newcommand{\PoneDenseEightTrainedSvNMean}{2.70} 
\newcommand{\PoneDenseEightTrainedSvNSD}{0.17} 
\newcommand{\PoneDenseEightTrainedSvN}{\PoneDenseEightTrainedSvNMean \pm \PoneDenseEightTrainedSvNSD} 
\newcommand{\PoneDenseEightTrainedChiTVMean}{9.8} 
\newcommand{\PoneDenseEightTrainedChiTVSD}{1.1} 
\newcommand{\PoneDenseEightTrainedChiTV}{\PoneDenseEightTrainedChiTVMean \pm \PoneDenseEightTrainedChiTVSD} 
\newcommand{\PoneDenseEightTrainedChiFidMean}{11.1} 
\newcommand{\PoneDenseEightTrainedChiFidSD}{0.7} 
\newcommand{\PoneDenseEightTrainedChiFid}{\PoneDenseEightTrainedChiFidMean \pm \PoneDenseEightTrainedChiFidSD} 
\newcommand{\PoneDenseEightTrainedDirTV}{0.0412} 
\newcommand{\PoneDenseEightTrainedGateTV}{0.2347} 
\newcommand{\PoneDenseEightTrainedQual}{7} 
\newcommand{\PoneDenseEightStratSvNMean}{2.88} 
\newcommand{\PoneDenseEightStratSvNSD}{0.14} 
\newcommand{\PoneDenseEightStratSvN}{\PoneDenseEightStratSvNMean \pm \PoneDenseEightStratSvNSD} 
\newcommand{\PoneDenseEightStratChiTVMean}{11.2} 
\newcommand{\PoneDenseEightStratChiTVSD}{0.6} 
\newcommand{\PoneDenseEightStratChiTV}{\PoneDenseEightStratChiTVMean \pm \PoneDenseEightStratChiTVSD} 
\newcommand{\PoneDenseEightStratChiFidMean}{11.9} 
\newcommand{\PoneDenseEightStratChiFidSD}{0.3} 
\newcommand{\PoneDenseEightStratChiFid}{\PoneDenseEightStratChiFidMean \pm \PoneDenseEightStratChiFidSD} 
\newcommand{\PoneDenseEightStratDirTV}{0.0618} 
\newcommand{\PoneDenseEightStratGateTV}{0.2705} 
\newcommand{\PoneDenseEightStratQual}{1} 
\newcommand{\PoneDenseEightGlobalSvNMean}{3.36} 
\newcommand{\PoneDenseEightGlobalSvNSD}{0.07} 
\newcommand{\PoneDenseEightGlobalSvN}{\PoneDenseEightGlobalSvNMean \pm \PoneDenseEightGlobalSvNSD} 
\newcommand{\PoneDenseEightGlobalChiTVMean}{13.1} 
\newcommand{\PoneDenseEightGlobalChiTVSD}{0.7} 
\newcommand{\PoneDenseEightGlobalChiTV}{\PoneDenseEightGlobalChiTVMean \pm \PoneDenseEightGlobalChiTVSD} 
\newcommand{\PoneDenseEightGlobalChiFidMean}{13.1} 
\newcommand{\PoneDenseEightGlobalChiFidSD}{0.7} 
\newcommand{\PoneDenseEightGlobalChiFid}{\PoneDenseEightGlobalChiFidMean \pm \PoneDenseEightGlobalChiFidSD} 
\newcommand{\PoneDenseEightGlobalDirTV}{0.1090} 
\newcommand{\PoneDenseEightGlobalGateTV}{0.4623} 
\newcommand{\PoneDenseEightGlobalQual}{0} 
\newcommand{\PoneDenseTwelveInitSvNMean}{1.10} 
\newcommand{\PoneDenseTwelveInitSvNSD}{0.02} 
\newcommand{\PoneDenseTwelveInitSvN}{\PoneDenseTwelveInitSvNMean \pm \PoneDenseTwelveInitSvNSD} 
\newcommand{\PoneDenseTwelveInitChiTVMean}{8.0} 
\newcommand{\PoneDenseTwelveInitChiTVSD}{0.0} 
\newcommand{\PoneDenseTwelveInitChiTV}{\PoneDenseTwelveInitChiTVMean \pm \PoneDenseTwelveInitChiTVSD} 
\newcommand{\PoneDenseTwelveInitChiFidMean}{8.0} 
\newcommand{\PoneDenseTwelveInitChiFidSD}{0.0} 
\newcommand{\PoneDenseTwelveInitChiFid}{\PoneDenseTwelveInitChiFidMean \pm \PoneDenseTwelveInitChiFidSD} 
\newcommand{\PoneDenseTwelveInitDirTV}{0.0000} 
\newcommand{\PoneDenseTwelveInitGateTV}{0.0007} 
\newcommand{\PoneDenseTwelveInitQual}{10} 
\newcommand{\PoneDenseTwelveTrainedSvNMean}{3.58} 
\newcommand{\PoneDenseTwelveTrainedSvNSD}{0.45} 
\newcommand{\PoneDenseTwelveTrainedSvN}{\PoneDenseTwelveTrainedSvNMean \pm \PoneDenseTwelveTrainedSvNSD} 
\newcommand{\PoneDenseTwelveTrainedChiTVMean}{31.2} 
\newcommand{\PoneDenseTwelveTrainedChiTVSD}{4.1} 
\newcommand{\PoneDenseTwelveTrainedChiTV}{\PoneDenseTwelveTrainedChiTVMean \pm \PoneDenseTwelveTrainedChiTVSD} 
\newcommand{\PoneDenseTwelveTrainedChiFidMean}{36.0} 
\newcommand{\PoneDenseTwelveTrainedChiFidSD}{3.3} 
\newcommand{\PoneDenseTwelveTrainedChiFid}{\PoneDenseTwelveTrainedChiFidMean \pm \PoneDenseTwelveTrainedChiFidSD} 
\newcommand{\PoneDenseTwelveTrainedDirTV}{0.0345} 
\newcommand{\PoneDenseTwelveTrainedGateTV}{0.2865} 
\newcommand{\PoneDenseTwelveTrainedQual}{8} 
\newcommand{\PoneDenseTwelveStratSvNMean}{4.31} 
\newcommand{\PoneDenseTwelveStratSvNSD}{0.64} 
\newcommand{\PoneDenseTwelveStratSvN}{\PoneDenseTwelveStratSvNMean \pm \PoneDenseTwelveStratSvNSD} 
\newcommand{\PoneDenseTwelveStratChiTVMean}{42.8} 
\newcommand{\PoneDenseTwelveStratChiTVSD}{6.3} 
\newcommand{\PoneDenseTwelveStratChiTV}{\PoneDenseTwelveStratChiTVMean \pm \PoneDenseTwelveStratChiTVSD} 
\newcommand{\PoneDenseTwelveStratChiFidMean}{45.6} 
\newcommand{\PoneDenseTwelveStratChiFidSD}{3.4} 
\newcommand{\PoneDenseTwelveStratChiFid}{\PoneDenseTwelveStratChiFidMean \pm \PoneDenseTwelveStratChiFidSD} 
\newcommand{\PoneDenseTwelveStratDirTV}{0.0924} 
\newcommand{\PoneDenseTwelveStratGateTV}{0.4164} 
\newcommand{\PoneDenseTwelveStratQual}{1} 
\newcommand{\PoneDenseTwelveGlobalSvNMean}{5.29} 
\newcommand{\PoneDenseTwelveGlobalSvNSD}{0.01} 
\newcommand{\PoneDenseTwelveGlobalSvN}{\PoneDenseTwelveGlobalSvNMean \pm \PoneDenseTwelveGlobalSvNSD} 
\newcommand{\PoneDenseTwelveGlobalChiTVMean}{52.0} 
\newcommand{\PoneDenseTwelveGlobalChiTVSD}{0.0} 
\newcommand{\PoneDenseTwelveGlobalChiTV}{\PoneDenseTwelveGlobalChiTVMean \pm \PoneDenseTwelveGlobalChiTVSD} 
\newcommand{\PoneDenseTwelveGlobalChiFidMean}{52.0} 
\newcommand{\PoneDenseTwelveGlobalChiFidSD}{0.0} 
\newcommand{\PoneDenseTwelveGlobalChiFid}{\PoneDenseTwelveGlobalChiFidMean \pm \PoneDenseTwelveGlobalChiFidSD} 
\newcommand{\PoneDenseTwelveGlobalDirTV}{0.1626} 
\newcommand{\PoneDenseTwelveGlobalGateTV}{0.4997} 
\newcommand{\PoneDenseTwelveGlobalQual}{0} 
\newcommand{\PoneDenseSixteenInitSvNMean}{1.12} 
\newcommand{\PoneDenseSixteenInitSvNSD}{0.04} 
\newcommand{\PoneDenseSixteenInitSvN}{\PoneDenseSixteenInitSvNMean \pm \PoneDenseSixteenInitSvNSD} 
\newcommand{\PoneDenseSixteenInitChiTVMean}{8.0} 
\newcommand{\PoneDenseSixteenInitChiTVSD}{0.0} 
\newcommand{\PoneDenseSixteenInitChiTV}{\PoneDenseSixteenInitChiTVMean \pm \PoneDenseSixteenInitChiTVSD} 
\newcommand{\PoneDenseSixteenInitChiFidMean}{8.0} 
\newcommand{\PoneDenseSixteenInitChiFidSD}{0.0} 
\newcommand{\PoneDenseSixteenInitChiFid}{\PoneDenseSixteenInitChiFidMean \pm \PoneDenseSixteenInitChiFidSD} 
\newcommand{\PoneDenseSixteenInitDirTV}{0.0000} 
\newcommand{\PoneDenseSixteenInitQual}{10} 
\newcommand{\PoneDenseSixteenTrainedSvNMean}{4.44} 
\newcommand{\PoneDenseSixteenTrainedSvNSD}{0.64} 
\newcommand{\PoneDenseSixteenTrainedSvN}{\PoneDenseSixteenTrainedSvNMean \pm \PoneDenseSixteenTrainedSvNSD} 
\newcommand{\PoneDenseSixteenTrainedChiTVMean}{105.6} 
\newcommand{\PoneDenseSixteenTrainedChiTVSD}{21.6} 
\newcommand{\PoneDenseSixteenTrainedChiTV}{\PoneDenseSixteenTrainedChiTVMean \pm \PoneDenseSixteenTrainedChiTVSD} 
\newcommand{\PoneDenseSixteenTrainedChiFidMean}{128.0} 
\newcommand{\PoneDenseSixteenTrainedChiFidSD}{15.1} 
\newcommand{\PoneDenseSixteenTrainedChiFid}{\PoneDenseSixteenTrainedChiFidMean \pm \PoneDenseSixteenTrainedChiFidSD} 
\newcommand{\PoneDenseSixteenTrainedDirTV}{0.0904} 
\newcommand{\PoneDenseSixteenTrainedGateTV}{0.3351} 
\newcommand{\PoneDenseSixteenTrainedQual}{1} 
\newcommand{\PoneDenseSixteenStratSvNMean}{5.82} 
\newcommand{\PoneDenseSixteenStratSvNSD}{0.63} 
\newcommand{\PoneDenseSixteenStratSvN}{\PoneDenseSixteenStratSvNMean \pm \PoneDenseSixteenStratSvNSD} 
\newcommand{\PoneDenseSixteenStratChiTVMean}{163.2} 
\newcommand{\PoneDenseSixteenStratChiTVSD}{28.0} 
\newcommand{\PoneDenseSixteenStratChiTV}{\PoneDenseSixteenStratChiTVMean \pm \PoneDenseSixteenStratChiTVSD} 
\newcommand{\PoneDenseSixteenStratChiFidMean}{185.6} 
\newcommand{\PoneDenseSixteenStratChiFidSD}{20.2} 
\newcommand{\PoneDenseSixteenStratChiFid}{\PoneDenseSixteenStratChiFidMean \pm \PoneDenseSixteenStratChiFidSD} 
\newcommand{\PoneDenseSixteenStratDirTV}{0.2058} 
\newcommand{\PoneDenseSixteenStratQual}{0} 
\newcommand{\PoneDenseSixteenGlobalSvNMean}{7.28} 
\newcommand{\PoneDenseSixteenGlobalSvNSD}{0.01} 
\newcommand{\PoneDenseSixteenGlobalSvN}{\PoneDenseSixteenGlobalSvNMean \pm \PoneDenseSixteenGlobalSvNSD} 
\newcommand{\PoneDenseSixteenGlobalChiTVMean}{224.0} 
\newcommand{\PoneDenseSixteenGlobalChiTVSD}{0.0} 
\newcommand{\PoneDenseSixteenGlobalChiTV}{\PoneDenseSixteenGlobalChiTVMean \pm \PoneDenseSixteenGlobalChiTVSD} 
\newcommand{\PoneDenseSixteenGlobalChiFidMean}{224.0} 
\newcommand{\PoneDenseSixteenGlobalChiFidSD}{0.0} 
\newcommand{\PoneDenseSixteenGlobalChiFid}{\PoneDenseSixteenGlobalChiFidMean \pm \PoneDenseSixteenGlobalChiFidSD} 
\newcommand{\PoneDenseSixteenGlobalDirTV}{0.3608} 
\newcommand{\PoneDenseSixteenGlobalGateTV}{0.5655} 
\newcommand{\PoneDenseSixteenGlobalQual}{0} 
\newcommand{\PoneDenseEightQuotSvNMean}{3.00} 
\newcommand{\PoneDenseEightQuotSvNSD}{0.13} 
\newcommand{\PoneDenseEightQuotSvN}{\PoneDenseEightQuotSvNMean \pm \PoneDenseEightQuotSvNSD} 
\newcommand{\PoneDenseEightQuotChiTVMean}{11.3} 
\newcommand{\PoneDenseEightQuotChiTVSD}{0.7} 
\newcommand{\PoneDenseEightQuotChiTV}{\PoneDenseEightQuotChiTVMean \pm \PoneDenseEightQuotChiTVSD} 
\newcommand{\PoneDenseEightQuotChiFidMean}{12.1} 
\newcommand{\PoneDenseEightQuotChiFidSD}{0.6} 
\newcommand{\PoneDenseEightQuotChiFid}{\PoneDenseEightQuotChiFidMean \pm \PoneDenseEightQuotChiFidSD} 
\newcommand{\PoneDenseEightQuotDirTV}{0.0696} 
\newcommand{\PoneDenseEightQuotGateTV}{0.2934} 
\newcommand{\PoneDenseEightQuotQual}{1} 
\newcommand{\PoneDenseSixteenHalfCapTrQual}{10} 
\newcommand{\PoneDenseSixteenHalfCapTrTV}{0.0215} 
\newcommand{\PoneDenseSixteenHalfCapStQual}{1} 
\newcommand{\PoneDenseSixteenHalfCapGlQual}{0} 
\newcommand{\PoneOrderTrIqpoptTV}{0.235} 
\newcommand{\PoneOrderTrMinTV}{0.199} 
\newcommand{\PoneOrderTrMaxTV}{0.285} 
\newcommand{\PoneOrderChiMin}{14.9} 
\newcommand{\PoneOrderTrDirChi}{9.8} 
\newcommand{\PoneBlockEightLadderTV}{0.2861} 
\newcommand{\PoneBlockEightTV}{0.1454} 
\newcommand{\PoneBlockEightDirTV}{0.0695} 
\newcommand{\PoneBlockTwelveLadderTV}{0.2862} 
\newcommand{\PoneBlockTwelveTV}{0.1246} 
\newcommand{\PoneBlockTwelveDirTV}{0.0380} 
\newcommand{\PoneDenseEightRefIsingSvNMean}{1.01} 
\newcommand{\PoneDenseEightRefIsingSvNSD}{0.24} 
\newcommand{\PoneDenseEightRefIsingSvN}{\PoneDenseEightRefIsingSvNMean \pm \PoneDenseEightRefIsingSvNSD} 
\newcommand{\PoneDenseEightRefIsingChiTVMean}{6.4} 
\newcommand{\PoneDenseEightRefIsingChiTVSD}{0.8} 
\newcommand{\PoneDenseEightRefIsingChiTV}{\PoneDenseEightRefIsingChiTVMean \pm \PoneDenseEightRefIsingChiTVSD} 
\newcommand{\PoneDenseEightRefIsingDirTV}{0.0088} 
\newcommand{\PoneDenseEightRefBornSvNMean}{1.18} 
\newcommand{\PoneDenseEightRefBornSvNSD}{0.21} 
\newcommand{\PoneDenseEightRefBornSvN}{\PoneDenseEightRefBornSvNMean \pm \PoneDenseEightRefBornSvNSD} 
\newcommand{\PoneDenseEightRefBornChiTVMean}{8.1} 
\newcommand{\PoneDenseEightRefBornChiTVSD}{0.3} 
\newcommand{\PoneDenseEightRefBornChiTV}{\PoneDenseEightRefBornChiTVMean \pm \PoneDenseEightRefBornChiTVSD} 
\newcommand{\PoneDenseEightRefBornDirTV}{0.0223} 
\newcommand{\PoneDenseTwelveRefIsingSvNMean}{1.55} 
\newcommand{\PoneDenseTwelveRefIsingSvNSD}{0.19} 
\newcommand{\PoneDenseTwelveRefIsingSvN}{\PoneDenseTwelveRefIsingSvNMean \pm \PoneDenseTwelveRefIsingSvNSD} 
\newcommand{\PoneDenseTwelveRefIsingChiTVMean}{16.0} 
\newcommand{\PoneDenseTwelveRefIsingChiTVSD}{0.0} 
\newcommand{\PoneDenseTwelveRefIsingChiTV}{\PoneDenseTwelveRefIsingChiTVMean \pm \PoneDenseTwelveRefIsingChiTVSD} 
\newcommand{\PoneDenseTwelveRefIsingDirTV}{0.0014} 
\newcommand{\PoneDenseTwelveRefBornSvNMean}{2.07} 
\newcommand{\PoneDenseTwelveRefBornSvNSD}{0.14} 
\newcommand{\PoneDenseTwelveRefBornSvN}{\PoneDenseTwelveRefBornSvNMean \pm \PoneDenseTwelveRefBornSvNSD} 
\newcommand{\PoneDenseTwelveRefBornChiTVMean}{28.0} 
\newcommand{\PoneDenseTwelveRefBornChiTVSD}{4.2} 
\newcommand{\PoneDenseTwelveRefBornChiTV}{\PoneDenseTwelveRefBornChiTVMean \pm \PoneDenseTwelveRefBornChiTVSD} 
\newcommand{\PoneDenseTwelveRefBornDirTV}{0.0271} 
\newcommand{\PoneDenseSixteenRefIsingSvNMean}{1.38} 
\newcommand{\PoneDenseSixteenRefIsingSvNSD}{0.43} 
\newcommand{\PoneDenseSixteenRefIsingSvN}{\PoneDenseSixteenRefIsingSvNMean \pm \PoneDenseSixteenRefIsingSvNSD} 
\newcommand{\PoneDenseSixteenRefIsingChiTVMean}{24.0} 
\newcommand{\PoneDenseSixteenRefIsingChiTVSD}{8.4} 
\newcommand{\PoneDenseSixteenRefIsingChiTV}{\PoneDenseSixteenRefIsingChiTVMean \pm \PoneDenseSixteenRefIsingChiTVSD} 
\newcommand{\PoneDenseSixteenRefIsingDirTV}{0.0027} 
\newcommand{\PoneDenseSixteenRefBornSvNMean}{2.36} 
\newcommand{\PoneDenseSixteenRefBornSvNSD}{0.32} 
\newcommand{\PoneDenseSixteenRefBornSvN}{\PoneDenseSixteenRefBornSvNMean \pm \PoneDenseSixteenRefBornSvNSD} 
\newcommand{\PoneDenseSixteenRefBornChiTVMean}{105.6} 
\newcommand{\PoneDenseSixteenRefBornChiTVSD}{21.6} 
\newcommand{\PoneDenseSixteenRefBornChiTV}{\PoneDenseSixteenRefBornChiTVMean \pm \PoneDenseSixteenRefBornChiTVSD} 
\newcommand{\PoneDenseSixteenRefBornDirTV}{0.0777} 
\newcommand{\PoneIntEightTrStratP}{0.008} 
\newcommand{\PoneIntEightTrBornDiff}{2.1} 
\newcommand{\PoneIntTwelveTrStratP}{0.002} 
\newcommand{\PoneIntSixteenRefIsingChi}{16.1} 
\newcommand{\PoneIntSixteenTrStratP}{0.002} 
\newcommand{\PoneIntSixteenTrBornP}{0.016} 
\newcommand{\PoneIntSixteenTrBornDiff}{3.4} 
\newcommand{\PoneAblEightFullTVMean}{0.109} 
\newcommand{\PoneAblEightFullTVSD}{0.012} 
\newcommand{\PoneAblEightFullTV}{\PoneAblEightFullTVMean \pm \PoneAblEightFullTVSD} 
\newcommand{\PoneAblEightFullSvN}{2.703} 
\newcommand{\PoneAblEightFullDirTV}{0.0695} 
\newcommand{\PoneAblEightFullGateTV}{0.2861} 
\newcommand{\PoneAblEightZeroTVMean}{0.418} 
\newcommand{\PoneAblEightZeroTVSD}{0.053} 
\newcommand{\PoneAblEightZeroTV}{\PoneAblEightZeroTVMean \pm \PoneAblEightZeroTVSD} 
\newcommand{\PoneAblEightZeroSvN}{1.827} 
\newcommand{\PoneAblEightZeroDirTV}{0.0263} 
\newcommand{\PoneAblEightZeroGateTV}{0.0855} 
\newcommand{\PoneAblEightRetAllParams}{36} 
\newcommand{\PoneAblEightRetAllTrainMMD}{0.72} 
\newcommand{\PoneAblEightRetAllTVMean}{0.145} 
\newcommand{\PoneAblEightRetAllTVSD}{0.023} 
\newcommand{\PoneAblEightRetAllTV}{\PoneAblEightRetAllTVMean \pm \PoneAblEightRetAllTVSD} 
\newcommand{\PoneAblEightRetAllSvN}{2.409} 
\newcommand{\PoneAblEightRetAllDirTV}{0.0517} 
\newcommand{\PoneAblEightRetAllChi}{8.8} 
\newcommand{\PoneAblEightRetAllChiSD}{1.1} 
\newcommand{\PoneAblEightRetAllChiFull}{\PoneAblEightRetAllChi \pm \PoneAblEightRetAllChiSD} 
\newcommand{\PoneAblEightRetAllGateTV}{0.1673} 
\newcommand{\PoneAblEightRetLatParams}{20} 
\newcommand{\PoneAblEightRetLatTrainMMD}{1.06} 
\newcommand{\PoneAblEightRetLatTVMean}{0.172} 
\newcommand{\PoneAblEightRetLatTVSD}{0.029} 
\newcommand{\PoneAblEightRetLatTV}{\PoneAblEightRetLatTVMean \pm \PoneAblEightRetLatTVSD} 
\newcommand{\PoneAblEightRetLatSvN}{2.449} 
\newcommand{\PoneAblEightRetLatDirTV}{0.0843} 
\newcommand{\PoneAblEightRetLatChi}{10.9} 
\newcommand{\PoneAblEightRetLatChiSD}{2.4} 
\newcommand{\PoneAblEightRetLatChiFull}{\PoneAblEightRetLatChi \pm \PoneAblEightRetLatChiSD} 
\newcommand{\PoneAblEightRetLatGateTV}{0.1272} 
\newcommand{\PoneAblTwelveFullTVMean}{0.197} 
\newcommand{\PoneAblTwelveFullTVSD}{0.033} 
\newcommand{\PoneAblTwelveFullTV}{\PoneAblTwelveFullTVMean \pm \PoneAblTwelveFullTVSD} 
\newcommand{\PoneAblTwelveFullSvN}{3.578} 
\newcommand{\PoneAblTwelveFullDirTV}{0.0345} 
\newcommand{\PoneAblTwelveFullGateTV}{0.2865} 
\newcommand{\PoneAblTwelveZeroTVMean}{0.548} 
\newcommand{\PoneAblTwelveZeroTVSD}{0.067} 
\newcommand{\PoneAblTwelveZeroTV}{\PoneAblTwelveZeroTVMean \pm \PoneAblTwelveZeroTVSD} 
\newcommand{\PoneAblTwelveZeroSvN}{2.046} 
\newcommand{\PoneAblTwelveZeroDirTV}{0.0038} 
\newcommand{\PoneAblTwelveZeroGateTV}{0.0329} 
\newcommand{\PoneAblTwelveRetAllParams}{78} 
\newcommand{\PoneAblTwelveRetAllTrainMMD}{1.05} 
\newcommand{\PoneAblTwelveRetAllTVMean}{0.222} 
\newcommand{\PoneAblTwelveRetAllTVSD}{0.030} 
\newcommand{\PoneAblTwelveRetAllTV}{\PoneAblTwelveRetAllTVMean \pm \PoneAblTwelveRetAllTVSD} 
\newcommand{\PoneAblTwelveRetAllSvN}{2.901} 
\newcommand{\PoneAblTwelveRetAllDirTV}{0.0099} 
\newcommand{\PoneAblTwelveRetAllChi}{21.6} 
\newcommand{\PoneAblTwelveRetAllChiSD}{5.4} 
\newcommand{\PoneAblTwelveRetAllChiFull}{\PoneAblTwelveRetAllChi \pm \PoneAblTwelveRetAllChiSD} 
\newcommand{\PoneAblTwelveRetAllGateTV}{0.0737} 
\newcommand{\PoneAblTwelveRetLatParams}{36} 
\newcommand{\PoneAblTwelveRetLatTrainMMD}{1.36} 
\newcommand{\PoneAblTwelveRetLatTVMean}{0.237} 
\newcommand{\PoneAblTwelveRetLatTVSD}{0.036} 
\newcommand{\PoneAblTwelveRetLatTV}{\PoneAblTwelveRetLatTVMean \pm \PoneAblTwelveRetLatTVSD} 
\newcommand{\PoneAblTwelveRetLatSvN}{2.860} 
\newcommand{\PoneAblTwelveRetLatDirTV}{0.0177} 
\newcommand{\PoneAblTwelveRetLatChi}{24.8} 
\newcommand{\PoneAblTwelveRetLatChiSD}{7.0} 
\newcommand{\PoneAblTwelveRetLatChiFull}{\PoneAblTwelveRetLatChi \pm \PoneAblTwelveRetLatChiSD} 
\newcommand{\PoneAblTwelveRetLatGateTV}{0.0281} 
\newcommand{\PoneAblSixteenFullTVMean}{0.306} 
\newcommand{\PoneAblSixteenFullTVSD}{0.032} 
\newcommand{\PoneAblSixteenFullTV}{\PoneAblSixteenFullTVMean \pm \PoneAblSixteenFullTVSD} 
\newcommand{\PoneAblSixteenFullSvN}{4.438} 
\newcommand{\PoneAblSixteenFullDirTV}{0.0904} 
\newcommand{\PoneAblSixteenFullGateTV}{0.3351} 
\newcommand{\PoneAblSixteenZeroTVMean}{0.508} 
\newcommand{\PoneAblSixteenZeroTVSD}{0.045} 
\newcommand{\PoneAblSixteenZeroTV}{\PoneAblSixteenZeroTVMean \pm \PoneAblSixteenZeroTVSD} 
\newcommand{\PoneAblSixteenZeroSvN}{2.555} 
\newcommand{\PoneAblSixteenZeroDirTV}{0.0072} 
\newcommand{\PoneAblSixteenRetAllParams}{136} 
\newcommand{\PoneAblSixteenRetAllTrainMMD}{1.05} 
\newcommand{\PoneAblSixteenRetAllTVMean}{0.335} 
\newcommand{\PoneAblSixteenRetAllTVSD}{0.035} 
\newcommand{\PoneAblSixteenRetAllTV}{\PoneAblSixteenRetAllTVMean \pm \PoneAblSixteenRetAllTVSD} 
\newcommand{\PoneAblSixteenRetAllSvN}{3.293} 
\newcommand{\PoneAblSixteenRetAllDirTV}{0.0135} 
\newcommand{\PoneAblSixteenRetAllChi}{43.2} 
\newcommand{\PoneAblSixteenRetAllChiSD}{18.6} 
\newcommand{\PoneAblSixteenRetAllChiFull}{\PoneAblSixteenRetAllChi \pm \PoneAblSixteenRetAllChiSD} 
\newcommand{\PoneAblSixteenRetLatParams}{48} 
\newcommand{\PoneAblSixteenRetLatTrainMMD}{1.15} 
\newcommand{\PoneAblSixteenRetLatTVMean}{0.343} 
\newcommand{\PoneAblSixteenRetLatTVSD}{0.054} 
\newcommand{\PoneAblSixteenRetLatTV}{\PoneAblSixteenRetLatTVMean \pm \PoneAblSixteenRetLatTVSD} 
\newcommand{\PoneAblSixteenRetLatSvN}{3.073} 
\newcommand{\PoneAblSixteenRetLatDirTV}{0.0309} 
\newcommand{\PoneAblSixteenRetLatChi}{64.0} 
\newcommand{\PoneAblSixteenRetLatChiSD}{33.7} 
\newcommand{\PoneAblSixteenRetLatChiFull}{\PoneAblSixteenRetLatChi \pm \PoneAblSixteenRetLatChiSD} 
\newcommand{\PoneBenchEightFWHTPrepS}{0.0005} 
\newcommand{\PoneBenchEightFWHTSamp}{1.15} 
\newcommand{\PoneBenchEightFWHTMemKB}{4.0} 
\newcommand{\PoneBenchEightTTPrepS}{0.0012} 
\newcommand{\PoneBenchEightTTSamp}{9.1} 
\newcommand{\PoneBenchEightTTMemKB}{7.5} 
\newcommand{\PoneBenchEightTTTVMean}{0.0418} 
\newcommand{\PoneBenchEightGateCompS}{2.04} 
\newcommand{\PoneBenchEightGateCanonMs}{13.4} 
\newcommand{\PoneBenchEightGateMemKB}{10.6} 
\newcommand{\PoneBenchEightGateTVMean}{0.0000} 
\newcommand{\PoneBenchTwelveFWHTPrepS}{0.0015} 
\newcommand{\PoneBenchTwelveFWHTSamp}{1.42} 
\newcommand{\PoneBenchTwelveFWHTMemKB}{64.0} 
\newcommand{\PoneBenchTwelveTTPrepS}{0.0040} 
\newcommand{\PoneBenchTwelveTTSamp}{50.9} 
\newcommand{\PoneBenchTwelveTTMemKB}{101.0} 
\newcommand{\PoneBenchTwelveTTTVMean}{0.0370} 
\newcommand{\PoneBenchTwelveGateCompS}{20.0} 
\newcommand{\PoneBenchTwelveGateCanonMs}{69.5} 
\newcommand{\PoneBenchTwelveGateMemKB}{170.6} 
\newcommand{\PoneBenchTwelveGateTVMean}{0.0000} 
\newcommand{\PoneBenchSixteenFWHTPrepS}{0.0126} 
\newcommand{\PoneBenchSixteenFWHTSamp}{1.47} 
\newcommand{\PoneBenchSixteenFWHTMemKB}{1024.0} 
\newcommand{\PoneBenchSixteenTTPrepS}{0.0623} 
\newcommand{\PoneBenchSixteenTTSamp}{275.9} 
\newcommand{\PoneBenchSixteenTTMemKB}{1316.2} 
\newcommand{\PoneBenchSixteenTTTVMean}{0.0365} 
\newcommand{\PoneBenchSixteenGateCompS}{1508} 
\newcommand{\PoneBenchSixteenGateCanonMs}{172.6} 
\newcommand{\PoneBenchSixteenGateMemKB}{682.6} 
\newcommand{\PoneBenchSixteenGateTVMean}{0.3351} 
\newcommand{\PoneQANativeCXEight}{714} 
\newcommand{\PoneQANativeCXTwelve}{4004} 
\newcommand{\PoneQAEightTightTrainedComp}{10} 
\newcommand{\PoneQAEightTightTrainedCXMean}{153.5} 
\newcommand{\PoneQAEightTightTrainedCXSD}{23.3} 
\newcommand{\PoneQAEightTightTrainedCX}{\PoneQAEightTightTrainedCXMean \pm \PoneQAEightTightTrainedCXSD} 
\newcommand{\PoneQAEightTightTrainedRed}{4.76} 
\newcommand{\PoneQAEightTightTrainedDepMean}{126.0} 
\newcommand{\PoneQAEightTightTrainedDepSD}{35.9} 
\newcommand{\PoneQAEightTightTrainedDep}{\PoneQAEightTightTrainedDepMean \pm \PoneQAEightTightTrainedDepSD} 
\newcommand{\PoneQAEightTightTrainedFid}{0.9622} 
\newcommand{\PoneQAEightTightTrainedTV}{0.0670} 
\newcommand{\PoneQAEightTightStratComp}{9} 
\newcommand{\PoneQAEightTightStratCXMean}{165.2} 
\newcommand{\PoneQAEightTightStratCXSD}{19.4} 
\newcommand{\PoneQAEightTightStratCX}{\PoneQAEightTightStratCXMean \pm \PoneQAEightTightStratCXSD} 
\newcommand{\PoneQAEightTightStratRed}{4.37} 
\newcommand{\PoneQAEightTightStratDepMean}{181.6} 
\newcommand{\PoneQAEightTightStratDepSD}{22.8} 
\newcommand{\PoneQAEightTightStratDep}{\PoneQAEightTightStratDepMean \pm \PoneQAEightTightStratDepSD} 
\newcommand{\PoneQAEightTightStratFid}{0.9957} 
\newcommand{\PoneQAEightTightStratTV}{0.0095} 
\newcommand{\PoneQAEightTightGlobalComp}{10} 
\newcommand{\PoneQAEightTightGlobalCXMean}{161.6} 
\newcommand{\PoneQAEightTightGlobalCXSD}{10.9} 
\newcommand{\PoneQAEightTightGlobalCX}{\PoneQAEightTightGlobalCXMean \pm \PoneQAEightTightGlobalCXSD} 
\newcommand{\PoneQAEightTightGlobalRed}{4.44} 
\newcommand{\PoneQAEightTightGlobalDepMean}{188.0} 
\newcommand{\PoneQAEightTightGlobalDepSD}{7.0} 
\newcommand{\PoneQAEightTightGlobalDep}{\PoneQAEightTightGlobalDepMean \pm \PoneQAEightTightGlobalDepSD} 
\newcommand{\PoneQAEightTightGlobalFid}{1.0000} 
\newcommand{\PoneQAEightTightGlobalTV}{0.0000} 
\newcommand{\PoneQAEightLooseTrainedComp}{10} 
\newcommand{\PoneQAEightLooseTrainedCXMean}{109.5} 
\newcommand{\PoneQAEightLooseTrainedCXSD}{16.2} 
\newcommand{\PoneQAEightLooseTrainedCX}{\PoneQAEightLooseTrainedCXMean \pm \PoneQAEightLooseTrainedCXSD} 
\newcommand{\PoneQAEightLooseTrainedRed}{6.68} 
\newcommand{\PoneQAEightLooseTrainedDepMean}{100.4} 
\newcommand{\PoneQAEightLooseTrainedDepSD}{35.9} 
\newcommand{\PoneQAEightLooseTrainedDep}{\PoneQAEightLooseTrainedDepMean \pm \PoneQAEightLooseTrainedDepSD} 
\newcommand{\PoneQAEightLooseTrainedFid}{0.9050} 
\newcommand{\PoneQAEightLooseTrainedTV}{0.1185} 
\newcommand{\PoneQAEightLooseStratComp}{10} 
\newcommand{\PoneQAEightLooseStratCXMean}{126.9} 
\newcommand{\PoneQAEightLooseStratCXSD}{17.5} 
\newcommand{\PoneQAEightLooseStratCX}{\PoneQAEightLooseStratCXMean \pm \PoneQAEightLooseStratCXSD} 
\newcommand{\PoneQAEightLooseStratRed}{5.72} 
\newcommand{\PoneQAEightLooseStratDepMean}{96.2} 
\newcommand{\PoneQAEightLooseStratDepSD}{9.8} 
\newcommand{\PoneQAEightLooseStratDep}{\PoneQAEightLooseStratDepMean \pm \PoneQAEightLooseStratDepSD} 
\newcommand{\PoneQAEightLooseStratFid}{0.9079} 
\newcommand{\PoneQAEightLooseStratTV}{0.1334} 
\newcommand{\PoneQAEightLooseGlobalComp}{10} 
\newcommand{\PoneQAEightLooseGlobalCXMean}{148.1} 
\newcommand{\PoneQAEightLooseGlobalCXSD}{6.0} 
\newcommand{\PoneQAEightLooseGlobalCX}{\PoneQAEightLooseGlobalCXMean \pm \PoneQAEightLooseGlobalCXSD} 
\newcommand{\PoneQAEightLooseGlobalRed}{4.83} 
\newcommand{\PoneQAEightLooseGlobalDepMean}{131.4} 
\newcommand{\PoneQAEightLooseGlobalDepSD}{34.5} 
\newcommand{\PoneQAEightLooseGlobalDep}{\PoneQAEightLooseGlobalDepMean \pm \PoneQAEightLooseGlobalDepSD} 
\newcommand{\PoneQAEightLooseGlobalFid}{0.9318} 
\newcommand{\PoneQAEightLooseGlobalTV}{0.1078} 
\newcommand{\PoneQATwelveTightTrainedComp}{10} 
\newcommand{\PoneQATwelveTightTrainedCXMean}{1910.6} 
\newcommand{\PoneQATwelveTightTrainedCXSD}{139.8} 
\newcommand{\PoneQATwelveTightTrainedCX}{\PoneQATwelveTightTrainedCXMean \pm \PoneQATwelveTightTrainedCXSD} 
\newcommand{\PoneQATwelveTightTrainedRed}{2.11} 
\newcommand{\PoneQATwelveTightTrainedDepMean}{2438.8} 
\newcommand{\PoneQATwelveTightTrainedDepSD}{647.1} 
\newcommand{\PoneQATwelveTightTrainedDep}{\PoneQATwelveTightTrainedDepMean \pm \PoneQATwelveTightTrainedDepSD} 
\newcommand{\PoneQATwelveTightTrainedFid}{0.9711} 
\newcommand{\PoneQATwelveTightTrainedTV}{0.0432} 
\newcommand{\PoneQATwelveTightStratComp}{6} 
\newcommand{\PoneQATwelveTightStratCXMean}{2658.5} 
\newcommand{\PoneQATwelveTightStratCXSD}{827.7} 
\newcommand{\PoneQATwelveTightStratCX}{\PoneQATwelveTightStratCXMean \pm \PoneQATwelveTightStratCXSD} 
\newcommand{\PoneQATwelveTightStratRed}{1.63} 
\newcommand{\PoneQATwelveTightStratDepMean}{3081.2} 
\newcommand{\PoneQATwelveTightStratDepSD}{423.6} 
\newcommand{\PoneQATwelveTightStratDep}{\PoneQATwelveTightStratDepMean \pm \PoneQATwelveTightStratDepSD} 
\newcommand{\PoneQATwelveTightStratFid}{1.0000} 
\newcommand{\PoneQATwelveTightStratTV}{0.0000} 
\newcommand{\PoneQATwelveTightGlobalComp}{9} 
\newcommand{\PoneQATwelveTightGlobalCXMean}{2138.5} 
\newcommand{\PoneQATwelveTightGlobalCXSD}{525.6} 
\newcommand{\PoneQATwelveTightGlobalCX}{\PoneQATwelveTightGlobalCXMean \pm \PoneQATwelveTightGlobalCXSD} 
\newcommand{\PoneQATwelveTightGlobalRed}{1.94} 
\newcommand{\PoneQATwelveTightGlobalDepMean}{2818.3} 
\newcommand{\PoneQATwelveTightGlobalDepSD}{267.0} 
\newcommand{\PoneQATwelveTightGlobalDep}{\PoneQATwelveTightGlobalDepMean \pm \PoneQATwelveTightGlobalDepSD} 
\newcommand{\PoneQATwelveTightGlobalFid}{1.0000} 
\newcommand{\PoneQATwelveTightGlobalTV}{0.0000} 
\newcommand{\PoneQATwelveLooseTrainedComp}{10} 
\newcommand{\PoneQATwelveLooseTrainedCXMean}{1196.1} 
\newcommand{\PoneQATwelveLooseTrainedCXSD}{474.3} 
\newcommand{\PoneQATwelveLooseTrainedCX}{\PoneQATwelveLooseTrainedCXMean \pm \PoneQATwelveLooseTrainedCXSD} 
\newcommand{\PoneQATwelveLooseTrainedRed}{3.89} 
\newcommand{\PoneQATwelveLooseTrainedDepMean}{1112.5} 
\newcommand{\PoneQATwelveLooseTrainedDepSD}{617.0} 
\newcommand{\PoneQATwelveLooseTrainedDep}{\PoneQATwelveLooseTrainedDepMean \pm \PoneQATwelveLooseTrainedDepSD} 
\newcommand{\PoneQATwelveLooseTrainedFid}{0.9133} 
\newcommand{\PoneQATwelveLooseTrainedTV}{0.1038} 
\newcommand{\PoneQATwelveLooseStratComp}{8} 
\newcommand{\PoneQATwelveLooseStratCXMean}{2318.4} 
\newcommand{\PoneQATwelveLooseStratCXSD}{689.5} 
\newcommand{\PoneQATwelveLooseStratCX}{\PoneQATwelveLooseStratCXMean \pm \PoneQATwelveLooseStratCXSD} 
\newcommand{\PoneQATwelveLooseStratRed}{1.83} 
\newcommand{\PoneQATwelveLooseStratDepMean}{2778.5} 
\newcommand{\PoneQATwelveLooseStratDepSD}{626.4} 
\newcommand{\PoneQATwelveLooseStratDep}{\PoneQATwelveLooseStratDepMean \pm \PoneQATwelveLooseStratDepSD} 
\newcommand{\PoneQATwelveLooseStratFid}{0.9715} 
\newcommand{\PoneQATwelveLooseStratTV}{0.0355} 
\newcommand{\PoneQATwelveLooseGlobalComp}{9} 
\newcommand{\PoneQATwelveLooseGlobalCXMean}{2138.5} 
\newcommand{\PoneQATwelveLooseGlobalCXSD}{525.6} 
\newcommand{\PoneQATwelveLooseGlobalCX}{\PoneQATwelveLooseGlobalCXMean \pm \PoneQATwelveLooseGlobalCXSD} 
\newcommand{\PoneQATwelveLooseGlobalRed}{1.94} 
\newcommand{\PoneQATwelveLooseGlobalDepMean}{2818.3} 
\newcommand{\PoneQATwelveLooseGlobalDepSD}{267.0} 
\newcommand{\PoneQATwelveLooseGlobalDep}{\PoneQATwelveLooseGlobalDepMean \pm \PoneQATwelveLooseGlobalDepSD} 
\newcommand{\PoneQATwelveLooseGlobalFid}{1.0000} 
\newcommand{\PoneQATwelveLooseGlobalTV}{0.0000} 

\title{\textbf{Control Confounding and Accuracy--Cost Trade-offs in Matrix Product State Simulation of Classically Trained IQP Generative Models}}

\author{Gerhard Hellstern\textsuperscript{1}, Danyal Maheshwari\textsuperscript{1}, and Martin Zaefferer\textsuperscript{2}\\[0.4em]
\small \textsuperscript{1}Baden-W\"urttemberg Cooperative State University (DHBW) Stuttgart, Germany\\
\small \textsuperscript{2}Baden-W\"urttemberg Cooperative State University (DHBW) Ravensburg, Germany}

\date{December 2026}

\begin{document}
\maketitle

\begin{abstract}
Instantaneous Quantum Polynomial-time (IQP) Born machines can be trained classically via correlation losses before quantum-hardware sampling. Assessing whether trained states admit compact classical approximations is often obscured because tensor-network benchmarks conflate final-state entanglement, sequential gate contraction, and control design. We evaluate IQP circuits with up to four-body couplings trained on two-dimensional ferromagnetic Ising distributions using gate-by-gate Matrix Product State contraction, direct Tensor-Train Singular Value Decomposition (TT-SVD) on finer bond grids, all-cut Schmidt spectra, and causal ablations. On coarse bond grids, sequential contraction pushes trained and shuffled circuits to the full-rank cap, producing indistinguishable runtimes. Direct TT-SVD of the exact final statevector resolves this artifact: trained states saturate numerical Schmidt rank yet exhibit faster singular-value decay and lower, though still exponentially growing, approximate ranks than weight-stratified controls, though higher ranks than the phase-free target state $|\sqrt{P_{\mathrm{Ising}}}\rangle$. The gap to the controls is consistent with global shuffling moving initialization angles near $\pi/4$ onto multi-qubit gates and with higher-order angles co-adapting to pairwise couplings; the gap to the target is consistent with residual fit error and IQP phases. CNOT ladders compound gate-by-gate truncation errors. Exact fast Walsh--Hadamard evaluation remains feasible for $n \le 20$, and exact pairwise Boltzmann fits beat every trained IQP model.
\end{abstract}

\vspace{1ex}

\section{Introduction}
\label{sec:intro}

Quantum circuit Born machines~\cite{LiuWang2018,Benedetti2019,Coyle2020supremacy} built from Instantaneous Quantum Polynomial-time (IQP) circuits~\cite{ShepherdBremner2009,Bremner2011,Bremner2016} offer a well-studied architecture for discrete quantum generative modeling. Direct variational optimization on noisy quantum hardware suffers from barren plateaus and heavy shot-noise overhead~\cite{Rudolph2024,Cerezo2025}. To bypass hardware-in-the-loop training, Recio-Armengol \emph{et al.}~\cite{RecioArmengol2025,IQPopt2025} proposed a classical-training, quantum-deployment workflow: circuit parameters are optimized classically by minimizing the Maximum Mean Discrepancy (MMD), whose Pauli-$Z$ moments are estimated without bias by Monte Carlo, while bitstring sampling at deployment is reserved for a quantum processor. Assessing this workflow requires benchmarks that correctly report how compressible trained states are; at the widths studied here ($n \le 20$) exact simulation remains feasible, so we address how to measure compressibility rather than where classical simulation fails.

\subsection{Background and Related Literature}

Shepherd and Bremner~\cite{ShepherdBremner2009} introduced IQP circuits as commuting diagonal multi-qubit Pauli-$Z$ rotations applied between two uniform Hadamard layers. Approximate classical sampling from generic IQP distributions up to small multiplicative or total variation error collapses the polynomial hierarchy in worst-case~\cite{Bremner2011} and, under average-case hardness conjectures, average-case~\cite{Bremner2016,Bremner2017sparse} settings (see Hangleiter and Eisert~\cite{HangleiterEisert2023}). Born machines use this circuit family to match Born probabilities $P_{\bm{\theta}}(x) = |\langle x|\psi(\bm{\theta})\rangle|^2$ to target distributions~\cite{Coyle2020supremacy}, whose learnability has been analysed theoretically~\cite{Sweke2021,Hinsche2023}, and support applications such as Monte Carlo event generation~\cite{Kiss2022}. Although bitstring sampling from generic IQP states is classically hard, Van den Nest~\cite{VandenNest2011} and Schwarz and Van den Nest~\cite{SchwarzVandenNest2013} established a phase-difference identity expressing any Pauli-$Z$ expectation value as the average of $\cos(\phi(z) - \phi(z \oplus a))$ over uniformly random bitstrings $z$, allowing classical moment evaluation without forming the full statevector.

Because the Gaussian-kernel MMD loss~\cite{Gretton2012} expands into a positively weighted sum of squared Pauli-$Z$ moment differences, IQP Born machines can be trained classically without executing quantum circuits during optimization~\cite{RecioArmengol2025,IQPopt2025}. Recent studies map two practical boundaries of this approach and several extensions. First, escaping exponential gradient concentration depends on small-angle or data-dependent initialization~\cite{Lerch2026} and on the kernel and generator set~\cite{Shen2026}, while sampling hardness rooted in anticoncentration precludes trainability on average~\cite{LimitsGen2025}. Second, matching fixed-bandwidth low-order moments leaves higher-weight parities underconstrained, enabling classical moment spoofing~\cite{Kurkin2025,BornUltimatum2025,Crognaletti2026} and separating low training loss from out-of-sample generalization~\cite{Raj2026}. Empirical studies have further examined stabilizer magic on the probability simplex~\cite{Kruger2026}, hardware, compiled and noise-assisted deployments~\cite{BalloGimbernatShallow2026,Slim2026,Ryu2026}, and conditional or numerically encoded IQP circuits~\cite{BalloGimbernat2026,Krebsbach2026}. Across all of these settings, sound evaluation relies on strong classical baselines and unconfounded controls~\cite{Huang2021,Schuld2022,Bowles2024}.

Matrix Product States (MPS)~\cite{Vidal2003,Verstraete2008,Schollwock2011} represent an $n$-qubit state as a one-dimensional (1D) chain of tensors whose bond dimension $\chi$ caps the number of retained entanglement modes across each chain cut. Tensor-Train Singular Value Decomposition (TT-SVD)~\cite{Oseledets2011}, implemented in tensor-network libraries such as Quimb~\cite{Gray2018}, compresses a known exact statevector in one pass, while iterative Tucker state-preparation compilation (\texttt{Q-Tucker}, implemented in the \texttt{Q-Alchemy} SDK~\cite{Blank2026,QAlchemy2026}) factors low-rank statevectors into shallower CNOT circuits. Standard circuit interfaces such as Quimb's \texttt{CircuitMPS}, however, run MPS in a sequential gate-by-gate mode that decomposes each multi-qubit rotation into a CNOT ladder and truncates after every elementary gate. Sequential contraction can therefore depart widely from the intrinsic tensor-train compressibility of commuting IQP states. Conversely, even genuine 1D TT-SVD saturation does not prove classical hardness against full tensor-network contraction~\cite{Gray2021cotengra} or Heisenberg Pauli propagation~\cite{Angrisani2025}.

\subsection{Gate-by-Gate Runtime Parity as a Benchmarking Artifact, and Paper Outline}

Benchmarking classically trained IQP models with a standard gate-by-gate MPS simulator on a coarse dyadic bond grid produces a natural but misleading outcome: a circuit trained on a two-dimensional ferromagnetic Ising lattice and a control circuit formed by permuting its learned angles require indistinguishable bond dimensions and wall-clock runtimes to reach the accuracy threshold $\mathrm{TV} \le 0.05$, partly because a circuit that misses the threshold at every grid point below full rank is assigned the full-rank cap. We show that this parity follows from sequential gate contraction, grid coarseness, and confounded control design rather than from equal quantum-state complexity.

Separating intrinsic state structure from simulator mechanics yields three findings. First, although every circuit built from trained angles (trained and shuffled) with up to four-body couplings saturates full numerical Schmidt rank, direct TT-SVD compression of the exact final statevector exposes faster singular-value decay and lower qualifying bond dimensions for trained models than for randomized controls, though not down to the level of the phase-free target state. Second, sequential gate-by-gate contraction compounds intermediate CNOT-ladder entanglement excursions and repeated truncation losses before the final Hadamard layer, hiding sub-rank compressibility that direct TT-SVD recovers; \texttt{Q-Tucker} compilation~\cite{Blank2026,QAlchemy2026} does not separate trained circuits consistently from controls. Third, global angle shuffling moves single-qubit initialization angles near $\pi/4$ onto multi-qubit generators, artificially pushing entanglement toward volume-law scaling; isolating learned structure therefore demands weight-stratified controls and causal ablations of three- and four-body hyperedges.

Section~\ref{sec:theory} formalizes the four-body hypergraph ansatz, spin-flip symmetry, and control hierarchy; Section~\ref{sec:methods} evaluates generative quality against exact classical Boltzmann maximum-likelihood baselines; Section~\ref{sec:dense_mps} contrasts sequential gate-by-gate contraction against direct TT-SVD compression; and Section~\ref{sec:ablation_spectra} presents causal higher-order ablations, bipartite entanglement scaling, commuting fast Walsh--Hadamard transform (WHT) evaluation, and low-rank \texttt{Q-Tucker} synthesis. Section~\ref{sec:discussion} synthesizes the methodological rules, Appendix~\ref{app:proofs} provides elementary proofs, and Appendix~\ref{app:supp_tables} collects equivalence tests, contraction checks, and supplementary tables.

\section{Ansatz, Symmetry, and Control Hierarchy}
\label{sec:theory}

Table~\ref{tab:notation} summarizes the indexing, operator, logarithm, and distance conventions, together with the core concepts defined below.

\begin{table}[htbp]
\centering\footnotesize
\caption{Notation: general conventions (top) and core concepts of this study (bottom).}
\label{tab:notation}
\setlength{\tabcolsep}{6pt}
\begin{tabular}{lp{0.68\textwidth}}
\toprule
Symbol / Term & Plain-English meaning and convention \\
\midrule
Qubit \& spin index & $0$-based $j \in \{0,\dots,n-1\}$; Ising spin $z_j = 1 - 2x_j \in \{+1,-1\}$ \\
IQP phase gate & $\exp(-i\theta_k Z_{S_k}) = \mathrm{MultiRZ}_{S_k}(2\theta_k)$; $\bm{\theta}\mapsto -\bm{\theta}$ conjugates $|\psi\rangle$ ($P_{\bm{\theta}}, \langle Z_S\rangle, \lambda_{c,j}$ unchanged) \\
Logarithm bases & Entropies ($S_{\mathrm{vN}}$, binary entropy $h_2$) use $\log_2$ (bits); log-likelihoods and log-ratios use $\ln$ (nats, floor $10^{-12}$) \\
Total variation ($\mathrm{TV}$) & $\mathrm{TV}(P,Q) = \tfrac{1}{2}\|P - Q\|_1 = \tfrac{1}{2}\sum_{x\in\{0,1\}^n}|P(x) - Q(x)| \in [0,1]$ (max event probability gap) \\
\midrule
Pauli weight $w$, $M(n)$ & Support size $w = |S_k| \in \{1,2,3,4\}$ of generator $Z_{S_k}$; total rank-$4$ hyperedges $M(n) = \sum_{w=1}^4 \binom{n}{w}$ \\
Bipartition cut $c$ & Split $\{0,\dots,c-1\} \mid \{c,\dots,n-1\}$ in row-major big-endian order; central cut $c = n/2$ \\
Schmidt spectrum \& $\chi$ & Singular values $\lambda_{c,j}$ across cut $c$, entropy $S_{\mathrm{vN}}$, and MPS bond dimension $\chi$ ($\chi^*_{\mathrm{TV}}$: smallest $\chi$ with $\mathrm{TV}\le 0.05$) \\
Ising quality metrics & Exact Boltzmann distance $\mathrm{TV}_{\mathrm{Ising}}$, Gaussian-kernel $\mathrm{MMD}^2$, and pairwise correlation error $\mathrm{MAE}_{ZZ}$ \\
Simulation \& synthesis & Sequential gate-by-gate MPS (\texttt{CircuitMPS}, labeled \texttt{Gate-MPS} in tables and figures), direct TT-SVD, fast WHT, and \texttt{Q-Tucker} (fidelity-loss budget $\epsilon_{\max}$) \\
\bottomrule
\end{tabular}
\end{table}

\subsection{IQP Hypergraph Ansatz and \texorpdfstring{$\mathbb{Z}_2$}{Z2} Symmetry}

An $n$-qubit IQP Born machine prepares the state~\cite{Bremner2011,RecioArmengol2025}
\begin{equation}
    |\psi(\bm{\theta})\rangle = H^{\otimes n} \exp\!\left(-i H_Z(\bm{\theta})\right) H^{\otimes n} U_{\mathrm{sym}} |0\rangle^{\otimes n}, \qquad H_Z(\bm{\theta}) = \sum_{k=1}^M \theta_k Z_{S_k}.
    \label{eq:iqp_state}
\end{equation}
Each diagonal generator $Z_{S_k}$ acts as Pauli-$Z$ on the qubit subset $S_k$, whose size $w = |S_k|$ is its Pauli weight (weight $1$ for single-qubit rotations, weight $2$ for pairwise couplings, and weights $3$ or $4$ for higher-order multi-qubit gates). Shifting any angle $\theta_k$ by $\pi$ flips the global sign of $|\psi(\bm{\theta})\rangle$, leaving $P_{\bm{\theta}}(x) = |\langle x|\psi(\bm{\theta})\rangle|^2$ strictly $\pi$-periodic. Following the dense rank-$4$ hypergraph ansatz (\texttt{local\_gates(max\_weight=4)}) of \texttt{IQPopt}~\cite{RecioArmengol2025,IQPopt2025}, $\{S_k\}_{k=1}^M$ includes every qubit subset of weight $w \in \{1, 2, 3, 4\}$, giving
\begin{equation}
    M(n) = \sum_{w=1}^4 \binom{n}{w}.
    \label{eq:hypergraph_count}
\end{equation}
Across our benchmark widths $n \in \{8, 12, 16, 20\}$, the generator count $M(n)$ grows quartically and is combinatorially dominated by three- and four-body hyperedges.

Zero-field ferromagnetic Ising targets are invariant under flipping every spin simultaneously. To build this spin-flip ($\mathbb{Z}_2$) symmetry directly into the circuit (\texttt{spin\_sym=True}), the unitary $U_{\mathrm{sym}} = \exp(-i\frac{\pi}{4} Y_0 X_1 \cdots X_{n-1})$ prepares the entangled cat state $|\mathrm{GHZ}_+\rangle = (|0\rangle^{\otimes n} + |1\rangle^{\otimes n})/\sqrt{2}$ prior to the first Hadamard layer. Conjugating via $H^{\otimes n} Z_{S_k} H^{\otimes n} = X_{S_k}$ rewrites Eq.~\eqref{eq:iqp_state} as
\begin{equation}
    |\psi(\bm{\theta})\rangle = \exp\!\left(-i \sum_{k=1}^M \theta_k X_{S_k}\right) |\mathrm{GHZ}_+\rangle.
    \label{eq:ghz_form}
\end{equation}
Because the global bit-flip operator $X^{\otimes n}$ stabilizes $|\mathrm{GHZ}_+\rangle$ and commutes with every $X_{S_k}$, the resulting Born distribution obeys $P_{\bm{\theta}}(x) = P_{\bm{\theta}}(\bar{x})$ for $\bar{x} = (1-x_0,\dots,1-x_{n-1})$, fixing every single-qubit marginal to $1/2$.

\subsection{Data-Dependent Initialization and the Global Shuffling Confound}

To prevent exponentially small initial gradients~\cite{RecioArmengol2025,Lerch2026}, data-dependent initialization (implemented via \texttt{initialize\_\allowbreak from\_\allowbreak data}) sets starting angles from empirical training bit means $\bar{x}_i \approx 1/2$ and pairwise spin covariances $\mathrm{Cov}(z_i, z_j)$ via
\begin{equation}
    \theta_k^{(0)} = \begin{cases}
        \arcsin\!\left(\sqrt{\bar{x}_i}\right) \approx \frac{\pi}{4}, & |S_k| = 1, \\[4pt]
        0.01\pi \, \dfrac{\mathrm{Cov}(z_i, z_j)}{\max_{a<b}|\mathrm{Cov}(z_a, z_b)|}, & |S_k| = 2, \\[8pt]
        0, & |S_k| \in \{3, 4\}.
    \end{cases}
    \label{eq:data_init}
\end{equation}
When all multi-qubit angles vanish ($\theta_{|S|\ge 2} = 0$) and $n \ge 3$, single-qubit rotations $\exp(-i\theta_i^{(0)} X_i)$ acting on $|\mathrm{GHZ}_+\rangle$ factorize every distinct pairwise spin correlator into
\begin{equation}
    \langle Z_i Z_j \rangle_0 = \cos\!\bigl(2\theta_i^{(0)}\bigr)\,\cos\!\bigl(2\theta_j^{(0)}\bigr) \qquad (i \neq j,\; n \ge 3),
    \label{eq:zz_init}
\end{equation}
because the two-qubit operator $Y_i Y_j$ maps $|\mathrm{GHZ}_+\rangle$ to an orthogonal state whenever $n \ge 3$ (the full derivation and $n=2$ exception appear in Appendix~\ref{app:proofs}).

Setting $\theta_i^{(0)} \approx \pi/4$ therefore breaks the rigid GHZ correlation $\langle Z_i Z_j \rangle_0 = 1$ down to $\langle Z_i Z_j \rangle_0 \approx 0$ without increasing the $1$-bit bipartite entanglement of $|\mathrm{GHZ}_+\rangle$. Permuting angles \emph{globally} across Pauli weights, however, shifts these large $\approx \pi/4$ angles onto multi-qubit $X_{S_k}$ generators, where they act as near-Clifford entangling rotations (creating equal superpositions at $\pi/4$) that artificially push entanglement toward volume-law scaling (with subsystem qubit count rather than boundary area). At $n=8$, global spin-flip symmetry also pairs complementary four-body generators into identical actions on $|\mathrm{GHZ}_+\rangle$, motivating a pair-preserving quotient-stratified control (parameter-counting details appear in Appendix~\ref{app:n8_pairs}).

\subsection{Spectral Non-Invariance, Truncation Bounds, and Control Hierarchy}

Splitting the $n$ qubits at a bipartition cut $c \in \{1,\dots,n-1\}$ into $\{0,\dots,c-1\}$ and $\{c,\dots,n-1\}$ yields ordered Schmidt singular values $\lambda_{c,1} \ge \lambda_{c,2} \ge \dots \ge 0$ and von Neumann entanglement entropy $S_{\mathrm{vN}} = -\sum_j \lambda_{c,j}^2 \log_2 \lambda_{c,j}^2$. Although any angle permutation preserves the Euclidean norm of $\bm{\theta}$ and the Hilbert--Schmidt norm of $H_Z(\bm{\theta})$, norm preservation does not fix this Schmidt spectrum.

\begin{proposition}[Non-invariance of Schmidt spectrum under angle permutation]
\label{prop:counterexample}
For $n \ge 2$ with $U_{\mathrm{sym}} = I$ and generators $\{Z_0, Z_0 Z_1\}$, let $\bm{\theta}^{(a)} = (\alpha, 0)$ and $\bm{\theta}^{(b)} = (0, \alpha)$ with $\alpha \in (0, \pi/2)$. Both vectors have Euclidean norm $\alpha$, yet across $\{0\} \mid \{1,\dots,n-1\}$ the state $|\psi(\bm{\theta}^{(a)})\rangle = (\cos\alpha\,|0\rangle - i\sin\alpha\,|1\rangle) \otimes |0\rangle^{\otimes (n-1)}$ has Schmidt rank $\chi = 1$ and zero entropy, whereas $|\psi(\bm{\theta}^{(b)})\rangle$ has Schmidt probabilities $\{\cos^2\alpha, \sin^2\alpha\}$, rank $\chi = 2$, and von Neumann entropy $S_{\mathrm{vN}} = h_2(\sin^2\alpha)$, with $h_2(p) = -p\log_2 p - (1-p)\log_2(1-p)$.
\end{proposition}

Conjugating by $H^{\otimes n}$ maps $Z_S$ to $X_S$ acting on $|0\rangle^{\otimes n}$, so $\exp(-i\alpha X_0)$ acts solely on qubit $0$ and leaves the state separable across $\{0\} \mid \{1,\dots,n-1\}$. Moving the same angle onto $Z_0 Z_1$ applies $\exp(-i\alpha X_0 X_1) = \cos\alpha\,I - i\sin\alpha\,X_0 X_1$, coherently superposing $|0\rangle^{\otimes 2}$ and $-i|1\rangle^{\otimes 2}$ on the first two qubits with singular values $\cos\alpha$ and $\sin\alpha$.

With total variation distance $\mathrm{TV}$ as defined in Table~\ref{tab:notation}, truncating an exact normalized state $|\psi\rangle$ across a single cut $c$ by discarding Schmidt tail weight $\epsilon_c(\chi) = \sum_{j > \chi} \lambda_{c,j}^2$ produces a renormalized state $|\phi_\chi\rangle$ satisfying
\begin{equation}
    \mathrm{TV}(P_\psi, P_{\phi_\chi}) \le \sqrt{\epsilon_c(\chi)},
    \label{eq:tv_upper_bound}
\end{equation}
while sweeping orthogonal projections across all $n-1$ cuts via direct TT-SVD obeys Oseledets' multi-cut bound $\||\psi\rangle - |\tilde{\psi}_\chi\rangle\|_2 \le \sqrt{\sum_{c=1}^{n-1}\epsilon_c(\chi)}$~\cite{Oseledets2011} (Eq.~\eqref{eq:tv_upper_bound} and the resulting multi-cut TV bound are derived in Appendix~\ref{app:proofs}).

To separate initialization scale, pairwise lattice geometry, and higher-order co-adaptation, we evaluate six circuit variants per seed: \textbf{Untrained Init} [Eq.~\eqref{eq:data_init}], \textbf{Trained} (converged via classical MMD optimization; training budget in Appendix~\ref{app:tost_spoofing}), \textbf{Shuffle $w=2$ Only}, \textbf{Shuffle $w=3,4$ Only}, \textbf{Weight-Stratified Shuffled} (independent permutations within each weight $w \in \{1,2,3,4\}$, augmented at $n=8$ by pair-preserving \textbf{Quotient Stratified Shuffled}), and \textbf{Global Shuffled} (one uniform permutation across all $M(n)$ generators).

\section{Generative Quality and Classical Baselines}
\label{sec:methods}

\subsection{Periodic Two-Dimensional Ferromagnetic Ising Protocol}

Following Recio-Armengol \emph{et al.}~\cite{RecioArmengol2025,IQPopt2025}, we train and evaluate IQP circuits on periodic two-dimensional ferromagnetic Ising tori at qubit widths $n \in \{8, 12, 16, 20\}$ across $N=10$ random seeds (exact torus dimensions, edge counts, and seed subsets for expensive sweeps are listed in Appendix~\ref{app:tost_spoofing}). Nearest-neighbor couplings are drawn independently as $J_{ij} \sim \mathrm{Uniform}(0.0, 2.0)$ (mean $1.0$) at temperature $T = 3.0$, defining the target Boltzmann distribution
\begin{equation}
    P_{\mathrm{Ising}}(x) = \frac{1}{Z} \exp\!\left(\frac{1}{T}\sum_{(i,j)\in\mathcal{E}} J_{ij}\, z_i z_j\right)
    \label{eq:p_ising}
\end{equation}
in the correlated paramagnetic phase above the uniform square-lattice Onsager critical temperature ($T_c \approx 2.27$). Each seed provides $N_{\mathrm{train}} = 1000$ training bitstrings and $N_{\mathrm{test}} = 1000$ held-out test bitstrings, enabling an explicit test of out-of-sample generalization~\cite{Raj2026,Slim2026}.

\subsection{Classical Boltzmann Baselines and Evaluation Metrics}

We compare the quantum distributions against exact classical pairwise Boltzmann maximum-likelihood (MLE) baselines fitted to the training bitstrings via convex damped-Newton Fisher scoring: an oracle-graph model knowing the true torus edges (\texttt{Ising MLE (Oracle Graph)}) and an agnostic model fitting all $\binom{n}{2}$ spin pairs (\texttt{Ising MLE (All-to-All)}). We also include the $\mathbb{Z}_2$-symmetrized training histogram (\texttt{Empirical Train Data}) and the uniform distribution $2^{-n}$.

Generative quality is assessed by three exact metrics: total variation distance to the true Boltzmann law,
\begin{equation}
    \mathrm{TV}_{\mathrm{Ising}}(P) = \frac{1}{2}\sum_{x \in \{0,1\}^n} \bigl| P(x) - P_{\mathrm{Ising}}(x) \bigr|,
    \label{eq:tv_ising_def}
\end{equation}
held-out Gaussian-kernel MMD squared averaged over bandwidths $\Sigma = \{0.6, 1.3\}$~\cite{RecioArmengol2025,IQPopt2025} with Hamming kernel $k_\sigma(x,y) = \exp(-d_H(x,y)/(2\sigma^2))$ against $P_{\mathrm{test}}$,
\begin{equation}
    \mathrm{MMD}^2 = \frac{1}{|\Sigma|}\sum_{\sigma\in\Sigma} \sum_{x,y \in \{0,1\}^n} \bigl(P(x) - P_{\mathrm{test}}(x)\bigr)\, k_\sigma(x,y)\, \bigl(P(y) - P_{\mathrm{test}}(y)\bigr),
    \label{eq:mmd2_def}
\end{equation}
and mean absolute pairwise spin-correlation error over all $M_2 = \binom{n}{2}$ pairs,
\begin{equation}
    \mathrm{MAE}_{ZZ}(P) = \frac{1}{M_2} \sum_{0 \le i < j < n} \Bigl| \langle Z_i Z_j \rangle_P - \langle Z_i Z_j \rangle_{P_{\mathrm{test}}} \Bigr|.
    \label{eq:mae_zz_def}
\end{equation}

\subsection{Generative Generalization and Higher-Order Moment Coupling}

Before evaluating tensor-network compressibility, we verify that classical MMD training recovers the underlying Boltzmann distribution rather than memorizing training samples. Because the data-generating process belongs to the pairwise Boltzmann family of Eq.~\eqref{eq:p_ising}, exact classical maximum-likelihood estimation attains the smallest Boltzmann total variation error, paying a modest finite-sample penalty when fitting all $\binom{n}{2}$ spin pairs instead of the oracle lattice $\mathcal{E}$. At $n=12$ and $n=16$, where $N_{\mathrm{train}}=1000$ samples sparsely cover $\{0,1\}^n$, the trained IQP circuit generalizes far closer to $P_{\mathrm{Ising}}$ than \texttt{Empirical Train Data} while matching the pairwise spin correlations of the agnostic \texttt{Ising MLE (All-to-All)}. It stays above the exact parametric \texttt{Ising MLE (Oracle Graph)} reference, and the gap in $\mathrm{TV}_{\mathrm{Ising}}$ widens with $n$, which we attribute to the finite-sample mismatch between MMD and MLE, although incomplete stochastic MMD optimization cannot be excluded (Table~\ref{tab:quality}).

\begin{table}[htbp]
\centering
\caption{Generative quality across $n \in \{8, 12, 16\}$ ($N=10$ seeds), ordered by exact Boltzmann distance $\mathrm{TV}_{\mathrm{Ising}}$ [Eq.~\eqref{eq:tv_ising_def}, mean $\pm$ standard deviation (SD)], alongside ensemble-mean held-out $\text{Test }\mathrm{MMD}^2$ ($\times 10^{-3}$) [Eq.~\eqref{eq:mmd2_def}] and pairwise error $\mathrm{MAE}_{ZZ}$ [Eq.~\eqref{eq:mae_zz_def}] (best per $n$ in bold).}
\label{tab:quality}
\footnotesize
\setlength{\tabcolsep}{6pt}
\begin{tabular}{lllccc}
\toprule
Size & Model / Baseline & Class & $\mathrm{TV}_{\mathrm{Ising}}$ & Test $\mathrm{MMD}^2$ ($\times 10^{-3}$) & $\mathrm{MAE}_{ZZ}$ \\
\midrule
$n=8$  & \texttt{Ising MLE (Oracle Graph)} & Classical & $\mathbf{\PoneQualEightOracleTV}$ & $\mathbf{\PoneQualEightOracleMMD}$ & $\mathbf{\PoneQualEightOracleMAE}$ \\
$n=8$  & \texttt{Ising MLE (All-to-All)}   & Classical & $\PoneQualEightAllToAllTV$        & $\PoneQualEightAllToAllMMD$        & $\PoneQualEightAllToAllMAE$ \\
$n=8$  & \textbf{Trained IQP}              & Quantum   & $\PoneQualEightTrainedTV$         & $\PoneQualEightTrainedMMD$         & $\PoneQualEightTrainedMAE$ \\
$n=8$  & \texttt{Empirical Train Data}     & Classical & $\PoneQualEightEmpTV$             & $\PoneQualEightEmpMMD$             & $\PoneQualEightEmpMAE$ \\
$n=8$  & Stratified Shuffled               & Quantum   & $\PoneQualEightStratTV$           & $\PoneQualEightStratMMD$           & $\PoneQualEightStratMAE$ \\
$n=8$  & \texttt{Uniform} ($2^{-n}$)       & Classical & $\PoneQualEightUnifTV$            & $\PoneQualEightUnifMMD$            & $\PoneQualEightUnifMAE$ \\
$n=8$  & Global Shuffled                   & Quantum   & $\PoneQualEightGlobalTV$          & $\PoneQualEightGlobalMMD$          & $\PoneQualEightGlobalMAE$ \\
$n=8$  & Untrained Init                    & Quantum   & $\PoneQualEightInitTV$            & $\PoneQualEightInitMMD$            & $\PoneQualEightInitMAE$ \\
\midrule
$n=12$ & \texttt{Ising MLE (Oracle Graph)} & Classical & $\mathbf{\PoneQualTwelveOracleTV}$ & $\mathbf{\PoneQualTwelveOracleMMD}$ & $\mathbf{\PoneQualTwelveOracleMAE}$ \\
$n=12$ & \texttt{Ising MLE (All-to-All)}   & Classical & $\PoneQualTwelveAllToAllTV$        & $\PoneQualTwelveAllToAllMMD$        & $\PoneQualTwelveAllToAllMAE$ \\
$n=12$ & \textbf{Trained IQP}              & Quantum   & $\PoneQualTwelveTrainedTV$         & $\PoneQualTwelveTrainedMMD$         & $\PoneQualTwelveTrainedMAE$ \\
$n=12$ & \texttt{Empirical Train Data}     & Classical & $\PoneQualTwelveEmpTV$             & $\PoneQualTwelveEmpMMD$             & $\PoneQualTwelveEmpMAE$ \\
$n=12$ & Stratified Shuffled               & Quantum   & $\PoneQualTwelveStratTV$           & $\PoneQualTwelveStratMMD$           & $\PoneQualTwelveStratMAE$ \\
$n=12$ & \texttt{Uniform} ($2^{-n}$)       & Classical & $\PoneQualTwelveUnifTV$            & $\PoneQualTwelveUnifMMD$            & $\PoneQualTwelveUnifMAE$ \\
$n=12$ & Global Shuffled                   & Quantum   & $\PoneQualTwelveGlobalTV$          & $\PoneQualTwelveGlobalMMD$          & $\PoneQualTwelveGlobalMAE$ \\
$n=12$ & Untrained Init                    & Quantum   & $\PoneQualTwelveInitTV$            & $\PoneQualTwelveInitMMD$            & $\PoneQualTwelveInitMAE$ \\
\midrule
$n=16$ & \texttt{Ising MLE (Oracle Graph)} & Classical & $\mathbf{\PoneQualSixteenOracleTV}$ & $\mathbf{\PoneQualSixteenOracleMMD}$ & $\mathbf{\PoneQualSixteenOracleMAE}$ \\
$n=16$ & \texttt{Ising MLE (All-to-All)}   & Classical & $\PoneQualSixteenAllToAllTV$        & $\PoneQualSixteenAllToAllMMD$        & $\PoneQualSixteenAllToAllMAE$ \\
$n=16$ & \textbf{Trained IQP}              & Quantum   & $\PoneQualSixteenTrainedTV$         & $\PoneQualSixteenTrainedMMD$         & $\PoneQualSixteenTrainedMAE$ \\
$n=16$ & \texttt{Empirical Train Data}     & Classical & $\PoneQualSixteenEmpTV$             & $\PoneQualSixteenEmpMMD$             & $\PoneQualSixteenEmpMAE$ \\
$n=16$ & Stratified Shuffled               & Quantum   & $\PoneQualSixteenStratTV$           & $\PoneQualSixteenStratMMD$           & $\PoneQualSixteenStratMAE$ \\
$n=16$ & \texttt{Uniform} ($2^{-n}$)       & Classical & $\PoneQualSixteenUnifTV$            & $\PoneQualSixteenUnifMMD$            & $\PoneQualSixteenUnifMAE$ \\
$n=16$ & Global Shuffled                   & Quantum   & $\PoneQualSixteenGlobalTV$          & $\PoneQualSixteenGlobalMMD$          & $\PoneQualSixteenGlobalMAE$ \\
$n=16$ & Untrained Init                    & Quantum   & $\PoneQualSixteenInitTV$            & $\PoneQualSixteenInitMMD$            & $\PoneQualSixteenInitMAE$ \\
\bottomrule
\end{tabular}
\end{table}

By contrast, weight-stratified and quotient-stratified shuffles strongly degrade generative quality (Table~\ref{tab:quality} and Appendix Table~\ref{tab:quality_controls_supp}), while \texttt{Global Shuffled} eliminates spin correlations and \texttt{Untrained Init} retains only weak $0.01\pi$ pairwise initialization residuals, with both incurring larger Boltzmann errors than the uniform distribution $2^{-n}$. Partial permutations show how the four-body hypergraph encodes pairwise moments: letting $\mathcal{A}_{ij} = \{\,k : |S_k \cap \{i,j\}| \text{ is odd}\,\}$ denote the generators anticommuting with $Z_i Z_j$, commuting $Z_i Z_j$ through Eq.~\eqref{eq:ghz_form} cancels every commuting term and leaves
\begin{equation}
    \langle Z_i Z_j \rangle = \Bigl\langle \mathrm{GHZ}_+ \Bigm| Z_i Z_j \prod_{k \in \mathcal{A}_{ij}} \exp\!\bigl(-2i\theta_k X_{S_k}\bigr) \Bigm| \mathrm{GHZ}_+ \Bigr\rangle
    \label{eq:zz_higher_order}
\end{equation}
(derivation in Appendix~\ref{app:proofs}). Three- and four-body supports overlapping $\{i,j\}$ on exactly one qubit ($|S_k \cap \{i,j\}| = 1$) belong to $\mathcal{A}_{ij}$; consistent with this, permuting weights $w \in \{3,4\}$ alone disrupts pairwise correlations and Boltzmann accuracy even more strongly than permuting $w=2$ alone (Appendix Table~\ref{tab:quality_controls_supp}).

These observations also frame recent classical moment-spoofing results~\cite{Crognaletti2026}, where an efficient classical model matches a circuit's low-order Gaussian MMD score without sampling from the true quantum distribution. Because smooth Gaussian MMD weights decay exponentially with Pauli weight~\cite{Crognaletti2026,Raj2026}, fitting low-order Ising moments leaves high-weight parities underconstrained. Table~\ref{tab:quality} at $n=16$ illustrates this decoupling directly: \texttt{Trained IQP}, \texttt{Empirical Train Data}, and both \texttt{Ising MLE} baselines cluster closely in held-out $\mathrm{MMD}^2$ despite wide separation in exact $\mathrm{TV}_{\mathrm{Ising}}$, showing empirically that converged low-order moment losses alone do not certify distributional generalization~\cite{Raj2026}.

\section{Direct State Compression vs.\ Gate-by-Gate MPS Contraction}
\label{sec:dense_mps}

\subsection{Apparent Runtime Parity Under Sequential Gate-by-Gate Contraction}

\begin{figure}[htbp]
    \centering
    \includegraphics[width=0.94\textwidth]{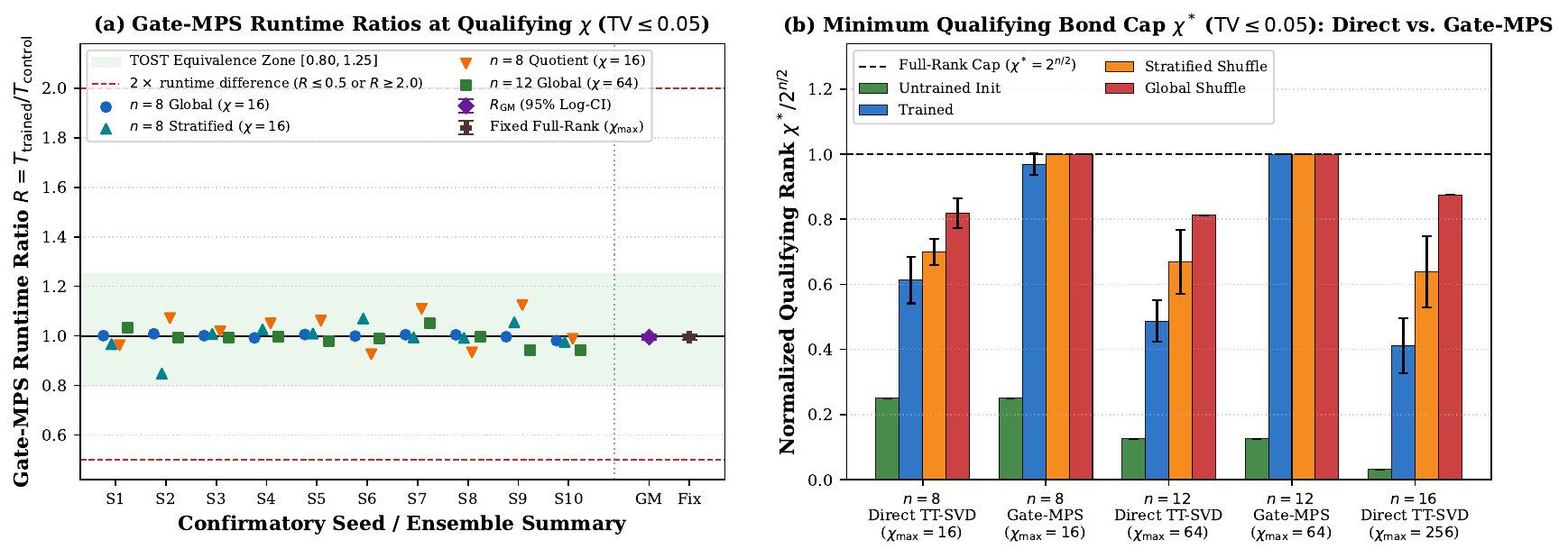}
    \caption{\textbf{Gate-by-gate runtime parity versus state compressibility.} (a) \texttt{CircuitMPS} runtime ratios at qualifying $\chi$ ($\mathrm{TV} \le 0.05$) across controls ($N=10$ seeds; the \texttt{Fix} / \texttt{Fixed Full-Rank} row pools runtime ratios measured directly at $\chi_{\max}=2^{n/2}$; equivalence tests, a sanity check, in Appendix~\ref{app:tost_spoofing}). (b) Normalized qualifying bond cap $\chi^* / 2^{n/2}$ separating direct TT-SVD from \texttt{Gate-MPS}.}
    \label{fig:forest}
\end{figure}

Running a standard gate-by-gate MPS simulator (\texttt{CircuitMPS}~\cite{Gray2018}, labeled \texttt{Gate-MPS} in figures and tables) on the dyadic grid $\chi \in \{8, 16, 32, 64\}$ assigns statistically indistinguishable runtimes to trained and randomized IQP circuits: at $n \in \{8, 12\}$, every post-training circuit misses $\mathrm{TV}(P_{\mathrm{MPS}}, P_{\mathrm{exact}}) \le 0.05$ below the full-rank cap $\chi_{\max} = 2^{n/2}$. Operating at identical saturating bond dimensions yields identical contraction graphs, so equal runtimes follow by construction; two one-sided equivalence tests (TOST) merely confirm this for the global, stratified, and quotient-stratified controls (Fig.~\ref{fig:forest}(a); Appendix~\ref{app:tost_spoofing}).

\subsection{Direct TT-SVD Compression and Sequential Contraction Mechanisms}

\begin{figure}[htbp]
    \centering
    \includegraphics[width=0.94\textwidth]{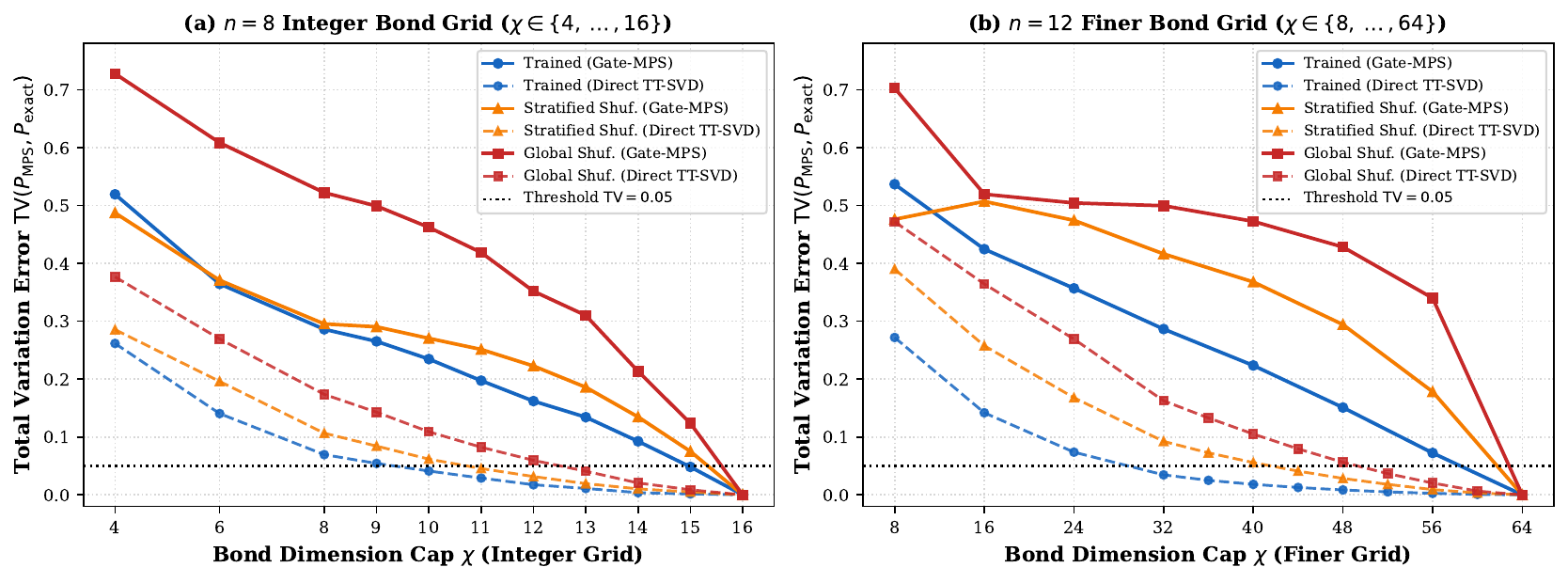}
    \caption{\textbf{Error scaling on finer bond grids.} Exact total variation error $\mathrm{TV}(P_{\mathrm{MPS}}, P_{\mathrm{exact}})$ across (a) integer bond caps at $n=8$ ($N=10$) and (b) finer bond caps at $n=12$ ($N=10$ for direct TT-SVD, dashed; $N=5$ for sequential \texttt{CircuitMPS}, solid), showing that direct TT-SVD reaches $\mathrm{TV} \le 0.05$ below full rank, whereas sequential contraction amplifies the error.}
    \label{fig:tv_scaling}
\end{figure}

Full-rank saturation in sequential gate-by-gate contraction does not mean that trained IQP states are intrinsically incompressible; separating final-state structure from simulator artifacts requires direct TT-SVD on finer bond-dimension grids. Because optimization assigns continuous nonzero angles to all $M(n)$ generators, every singular value above machine noise ($\lambda_{c,j} > 10^{-10}$) remains active and numerical Schmidt rank reaches $2^{n/2}$ for trained and shuffled circuits alike. Operational compressibility depends instead on singular-value decay, quantified by the approximate rank $\chi^*_{\mathrm{TV}}$ (the smallest bond dimension achieving $\mathrm{TV} \le 0.05$). We compare sequential gate-by-gate MPS against single-shot \textbf{direct TT-SVD compression} of the exact final statevector on finer bond grids (integer steps at $n=8$, steps of $4$--$32$ at $n \in \{12, 16\}$), qualifying $\chi$ either by total variation (Table~\ref{tab:dense_grid}, Fig.~\ref{fig:tv_scaling}) or by phase-sensitive pure-state fidelity $\mathcal{F}_{\mathrm{exact}} = |\langle\psi_{\mathrm{exact}}|\psi_{\mathrm{MPS}}\rangle|^2 \ge 0.99$ (Table~\ref{tab:dense_grid_fidelity} in Appendix~\ref{app:supp_tables}).

\begin{table}[htbp]
\centering
\caption{Half-cut entropy $S_{\mathrm{vN}}$ and direct qualifying caps $\chi^*_{\mathrm{TV}}$ ($\mathrm{TV}\le 0.05$, both mean $\pm$ SD) alongside ensemble-mean direct TT-SVD and \texttt{Gate-MPS} errors at a fixed sub-rank probe $\chi$ (first column) ($N=10$ seeds; $N=5$ for $n=12$ \texttt{Gate-MPS}; \textnormal{``---''} marks unrun or inapplicable entries; lowest post-training values in bold). Reference rows: phase-free states of $P_{\mathrm{Ising}}$ and of each trained $P_\theta$.}
\label{tab:dense_grid}
\footnotesize
\setlength{\tabcolsep}{5pt}
\begin{tabular}{llcccc}
\toprule
Size (Probe $\chi$) & Circuit Variant & Half-Cut $S_{\mathrm{vN}}$ [bits] & Direct $\chi^*_{\mathrm{TV}}$ & Direct $\mathrm{TV}$ & Gate-MPS $\mathrm{TV}$ \\
\midrule
$n=8$ ($\chi=8$)   & Untrained Init               & $\PoneDenseEightInitSvN$             & $\PoneDenseEightInitChiTV$             & $\PoneDenseEightInitDirTV$            & $\PoneDenseEightInitGateTV$ \\
$n=8$ ($\chi=10$)  & \textbf{Trained IQP}         & $\mathbf{\PoneDenseEightTrainedSvN}$ & $\mathbf{\PoneDenseEightTrainedChiTV}$ & $\mathbf{\PoneDenseEightTrainedDirTV}$& $\mathbf{\PoneDenseEightTrainedGateTV}$ \\
$n=8$ ($\chi=10$)  & Stratified Shuffled          & $\PoneDenseEightStratSvN$            & $\PoneDenseEightStratChiTV$            & $\PoneDenseEightStratDirTV$           & $\PoneDenseEightStratGateTV$ \\
$n=8$ ($\chi=10$)  & Quotient Stratified          & $\PoneDenseEightQuotSvN$             & $\PoneDenseEightQuotChiTV$             & $\PoneDenseEightQuotDirTV$            & $\PoneDenseEightQuotGateTV$ \\
$n=8$ ($\chi=10$)  & Global Shuffled              & $\PoneDenseEightGlobalSvN$           & $\PoneDenseEightGlobalChiTV$           & $\PoneDenseEightGlobalDirTV$          & $\PoneDenseEightGlobalGateTV$ \\
$n=8$ ($\chi=10$) & Target $\sqrt{P_{\mathrm{Ising}}}$ & $\PoneDenseEightRefIsingSvN$ & $\PoneDenseEightRefIsingChiTV$ & $\PoneDenseEightRefIsingDirTV$ & --- \\
$n=8$ ($\chi=10$) & Phase-free $\sqrt{P_\theta}$ & $\PoneDenseEightRefBornSvN$ & $\PoneDenseEightRefBornChiTV$ & $\PoneDenseEightRefBornDirTV$ & --- \\
\midrule
$n=12$ ($\chi=32$) & Untrained Init               & $\PoneDenseTwelveInitSvN$             & $\PoneDenseTwelveInitChiTV$             & $\PoneDenseTwelveInitDirTV$            & $\PoneDenseTwelveInitGateTV$ \\
$n=12$ ($\chi=32$) & \textbf{Trained IQP}         & $\mathbf{\PoneDenseTwelveTrainedSvN}$ & $\mathbf{\PoneDenseTwelveTrainedChiTV}$ & $\mathbf{\PoneDenseTwelveTrainedDirTV}$& $\mathbf{\PoneDenseTwelveTrainedGateTV}$ \\
$n=12$ ($\chi=32$) & Stratified Shuffled          & $\PoneDenseTwelveStratSvN$            & $\PoneDenseTwelveStratChiTV$            & $\PoneDenseTwelveStratDirTV$           & $\PoneDenseTwelveStratGateTV$ \\
$n=12$ ($\chi=32$) & Global Shuffled              & $\PoneDenseTwelveGlobalSvN$           & $\PoneDenseTwelveGlobalChiTV$           & $\PoneDenseTwelveGlobalDirTV$          & $\PoneDenseTwelveGlobalGateTV$ \\
$n=12$ ($\chi=32$) & Target $\sqrt{P_{\mathrm{Ising}}}$ & $\PoneDenseTwelveRefIsingSvN$ & $\PoneDenseTwelveRefIsingChiTV$ & $\PoneDenseTwelveRefIsingDirTV$ & --- \\
$n=12$ ($\chi=32$) & Phase-free $\sqrt{P_\theta}$ & $\PoneDenseTwelveRefBornSvN$ & $\PoneDenseTwelveRefBornChiTV$ & $\PoneDenseTwelveRefBornDirTV$ & --- \\
\midrule
$n=16$ ($\chi=64$) & Untrained Init               & $\PoneDenseSixteenInitSvN$             & $\PoneDenseSixteenInitChiTV$             & $\PoneDenseSixteenInitDirTV$            & --- \\
$n=16$ ($\chi=64$) & \textbf{Trained IQP}         & $\mathbf{\PoneDenseSixteenTrainedSvN}$ & $\mathbf{\PoneDenseSixteenTrainedChiTV}$ & $\mathbf{\PoneDenseSixteenTrainedDirTV}$& $\mathbf{\PoneDenseSixteenTrainedGateTV}$ \\
$n=16$ ($\chi=64$) & Stratified Shuffled          & $\PoneDenseSixteenStratSvN$            & $\PoneDenseSixteenStratChiTV$            & $\PoneDenseSixteenStratDirTV$           & --- \\
$n=16$ ($\chi=64$) & Global Shuffled              & $\PoneDenseSixteenGlobalSvN$           & $\PoneDenseSixteenGlobalChiTV$           & $\PoneDenseSixteenGlobalDirTV$          & $\PoneDenseSixteenGlobalGateTV$ \\
$n=16$ ($\chi=64$) & Target $\sqrt{P_{\mathrm{Ising}}}$ & $\PoneDenseSixteenRefIsingSvN$ & $\PoneDenseSixteenRefIsingChiTV$ & $\PoneDenseSixteenRefIsingDirTV$ & --- \\
$n=16$ ($\chi=64$) & Phase-free $\sqrt{P_\theta}$ & $\PoneDenseSixteenRefBornSvN$ & $\PoneDenseSixteenRefBornChiTV$ & $\PoneDenseSixteenRefBornDirTV$ & --- \\
\bottomrule
\end{tabular}
\end{table}

Table~\ref{tab:dense_grid} and Figs.~\ref{fig:forest}(b) and~\ref{fig:tv_scaling} confirm that trained IQP states require smaller approximate tensor-train ranks than every shuffled control under both $\mathrm{TV} \le 0.05$ and $\mathcal{F}_{\mathrm{exact}} \ge 0.99$ (Table~\ref{tab:dense_grid_fidelity}). In the ensemble mean, trained circuits reach $\mathrm{TV} \le 0.05$ at less than half the full-rank cap at $n=12$ and $n=16$ (with individual seeds varying around half the full-rank cap, and phase-sensitive $\mathcal{F}_{\mathrm{exact}} \ge 0.99$ requiring slightly higher caps), and at $n=8$ they still need smaller caps than both the weight-stratified and the pair-preserving \texttt{Quotient Stratified} controls. The gap to the weight-stratified control is modest at $n=8$ and widens with width. Compressibility here means a smaller growth rate, not polynomial rank: trained $\chi^*_{\mathrm{TV}}$ rises from $\PoneDenseEightTrainedChiTVMean$ at $n=8$ to $\PoneDenseSixteenTrainedChiTVMean$ at $n=16$, roughly a factor of three per four added qubits against four at full rank.

The phase-free target state $|\sqrt{P_{\mathrm{Ising}}}\rangle$ is more compressible than any IQP state (mean $\chi^*_{\mathrm{TV}}$ of $\PoneDenseEightRefIsingChiTVMean$, $\PoneDenseTwelveRefIsingChiTVMean$ and $\PoneDenseSixteenRefIsingChiTVMean$ at $n=8$, $12$ and $16$), as expected for coherent thermal states of classical two-dimensional spin models, which are PEPS of bond dimension two~\cite{Verstraete2006}, whereas the phase-free state $|\sqrt{P_\theta}\rangle$ of each trained distribution needs only slightly lower rank than the trained IQP state at much lower entropy (Table~\ref{tab:dense_grid}). Bisecting $\chi^*_{\mathrm{TV}}$ over the integers, which resolves gaps the grid in Table~\ref{tab:dense_grid} hides at $n=16$, confirms both orderings on paired seeds: trained states need smaller bond dimensions than stratified controls (exact Wilcoxon $p=\PoneIntEightTrStratP$, $\PoneIntTwelveTrStratP$ and $\PoneIntSixteenTrStratP$) and $\PoneIntEightTrBornDiff$--$\PoneIntSixteenTrBornDiff$ more than $|\sqrt{P_\theta}\rangle$ ($p\le\PoneIntSixteenTrBornP$), while the coarse grid overstates the target rank (integer mean $\PoneIntSixteenRefIsingChi$ at $n=16$).

The excess rank over the target thus tracks the growing fit error of $P_\theta$ (Table~\ref{tab:quality}), and most of the excess entropy comes from the IQP phases. Lower ranks than the controls show that trained states lie closer to a weakly cut-correlated target, not that training finds a compact representation of it. A phase-randomized control with the same Born distribution, as used for magic by Kr\"uger and Mauerer~\cite{Kruger2026}, would isolate the phases directly.

Sequential gate-by-gate contraction loses this sub-rank compressibility not through the final local Hadamard layer $H^{\otimes n}$, which is a single-qubit product that leaves exact Schmidt singular values unchanged, but through repeated non-unitary SVD truncations applied \emph{between} non-local gates. Two mechanisms drive this degradation: (i) \emph{intra-gate CNOT excursions}, where decomposing each multi-qubit rotation into a CNOT ladder temporarily inflates entanglement inside the ladder, and (ii) \emph{inter-gate projection accumulation} across hundreds of sequentially truncated three- and four-body gates. A CNOT-free multi-site block-gate MPS contractor cuts sequential truncation error roughly in half at both $n=8$ and $n=12$, yet remaining inter-gate projections still keep it well above single-shot direct TT-SVD, confirming that both mechanisms contribute (Appendix~\ref{app:contraction_checks}, Table~\ref{tab:block_mps}).

\section{Causal Higher-Order Structure, Entanglement Hierarchy, and Circuit Synthesis}
\label{sec:ablation_spectra}

\subsection{Causal Role of Three- and Four-Body Hyperedges}

\begin{figure}[htbp]
    \centering
    \includegraphics[width=0.94\textwidth]{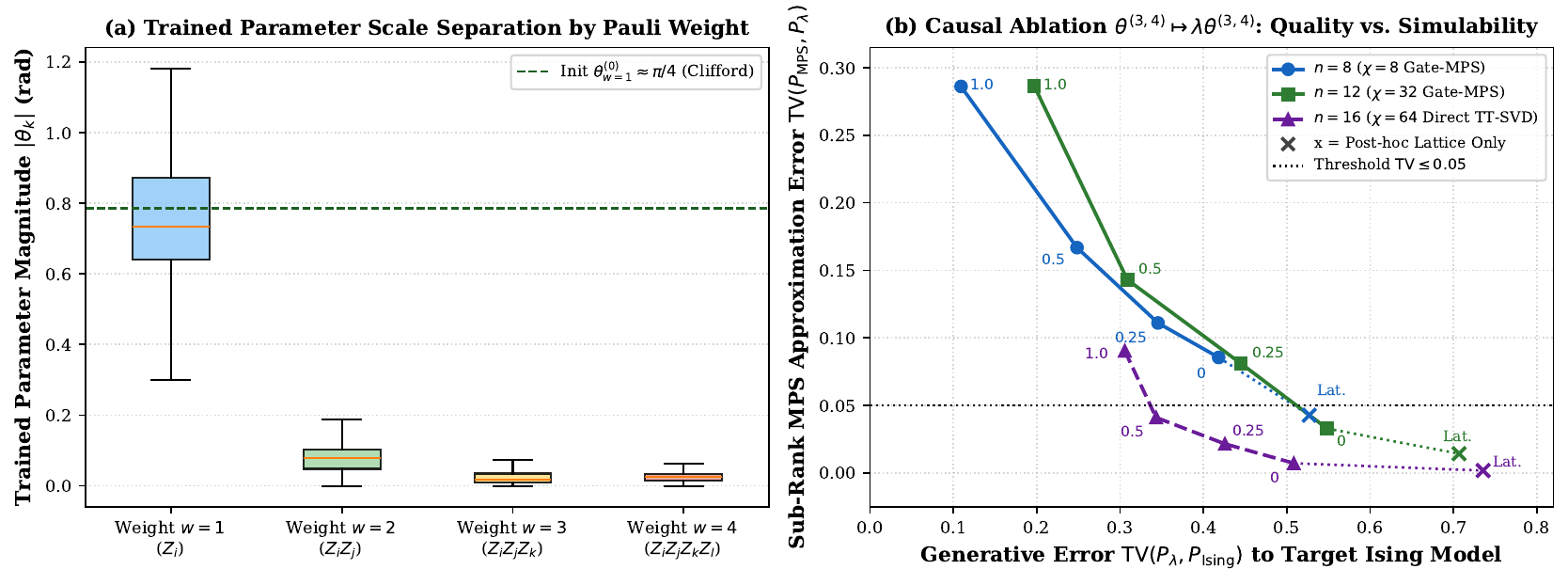}
    \caption{\textbf{Parameter scale separation and causal higher-order ablation.} (a) Trained magnitudes $|\theta_k|$ by Pauli weight $w \in \{1,2,3,4\}$. (b) Post-hoc scaling $\theta^{(3,4)} \mapsto \lambda \theta^{(3,4)}$ ($\lambda \in \{1.0, 0.5, 0.25, 0.0\}$ and post-hoc lattice-only; $N=10$, $N=5$ for $n=12$ \texttt{Gate-MPS}), trading Boltzmann accuracy against sub-rank MPS error.}
    \label{fig:quality}
\end{figure}

Although learned three- and four-body angles remain individually small compared with pairwise couplings, their combinatorial abundance strongly affects both Boltzmann generalization and sequential MPS contraction cost. Trained checkpoints show a clear separation of parameter scales by Pauli weight [Fig.~\ref{fig:quality}(a)]: single-qubit angles stay near $\pi/4$, pairwise couplings take moderate magnitudes, and three- and four-body angles stay small individually while dominating the gate count. We isolate their causal role by comparing continuous post-hoc scaling $\theta^{(3,4)} \mapsto \lambda\theta^{(3,4)}$ for $\lambda \in \{1.0, 0.5, 0.25, 0.0\}$ against from-scratch retraining of pure pairwise ($w \le 2$) IQP models (Table~\ref{tab:ablation} and Fig.~\ref{fig:quality}(b)).

\begin{table}[htbp]
\centering
\caption{Causal higher-order ablation ($\lambda \in \{1.0, 0.0\}$) versus converged pairwise retraining ($2500$ exact-WHT Adam steps) across $n \in \{8, 12, 16\}$, showing $\mathrm{TV}_{\mathrm{Ising}}$ (mean $\pm$ SD) and ensemble-mean $S_{\mathrm{vN}}$, \texttt{Direct TV}, and \texttt{Gate TV} ($N=10$; $N=5$ for $n=12$ \texttt{Gate-MPS}; \textnormal{``---''} unrun; lowest $\mathrm{TV}$ values per size in bold).}
\label{tab:ablation}
\footnotesize
\setlength{\tabcolsep}{4.5pt}
\begin{tabular}{llcccc}
\toprule
Size (Probe $\chi$) & Circuit / Retrained Ansatz & $\mathrm{TV}_{\mathrm{Ising}}$ & $S_{\mathrm{vN}}$ [bits] & Direct $\mathrm{TV}$ & Gate $\mathrm{TV}$ \\
\midrule
$n=8$ ($\chi=8$)   & $\lambda = 1.0$ (Full $w \le 4$)     & $\mathbf{\PoneAblEightFullTV}$   & $\PoneAblEightFullSvN$   & $\PoneAblEightFullDirTV$          & $\PoneAblEightFullGateTV$ \\
$n=8$ ($\chi=8$)   & $\lambda = 0.0$ (Post-hoc $w \le 2$) & $\PoneAblEightZeroTV$            & $\PoneAblEightZeroSvN$   & $\mathbf{\PoneAblEightZeroDirTV}$ & $\mathbf{\PoneAblEightZeroGateTV}$ \\
$n=8$ ($\chi=8$)   & Retrained $w \le 2$ (All-to-All)     & $\PoneAblEightRetAllTV$          & $\PoneAblEightRetAllSvN$ & $\PoneAblEightRetAllDirTV$        & $\PoneAblEightRetAllGateTV$ \\
$n=8$ ($\chi=8$)   & Retrained $w \le 2$ (Lattice)        & $\PoneAblEightRetLatTV$          & $\PoneAblEightRetLatSvN$ & $\PoneAblEightRetLatDirTV$        & $\PoneAblEightRetLatGateTV$ \\
\midrule
$n=12$ ($\chi=32$) & $\lambda = 1.0$ (Full $w \le 4$)     & $\mathbf{\PoneAblTwelveFullTV}$  & $\PoneAblTwelveFullSvN$  & $\PoneAblTwelveFullDirTV$         & $\PoneAblTwelveFullGateTV$ \\
$n=12$ ($\chi=32$) & $\lambda = 0.0$ (Post-hoc $w \le 2$) & $\PoneAblTwelveZeroTV$           & $\PoneAblTwelveZeroSvN$  & $\mathbf{\PoneAblTwelveZeroDirTV}$& $\PoneAblTwelveZeroGateTV$ \\
$n=12$ ($\chi=32$) & Retrained $w \le 2$ (All-to-All)     & $\PoneAblTwelveRetAllTV$         & $\PoneAblTwelveRetAllSvN$& $\PoneAblTwelveRetAllDirTV$       & $\PoneAblTwelveRetAllGateTV$ \\
$n=12$ ($\chi=32$) & Retrained $w \le 2$ (Lattice)        & $\PoneAblTwelveRetLatTV$         & $\PoneAblTwelveRetLatSvN$& $\PoneAblTwelveRetLatDirTV$       & $\mathbf{\PoneAblTwelveRetLatGateTV}$ \\
\midrule
$n=16$ ($\chi=64$) & $\lambda = 1.0$ (Full $w \le 4$)     & $\mathbf{\PoneAblSixteenFullTV}$ & $\PoneAblSixteenFullSvN$ & $\PoneAblSixteenFullDirTV$        & $\PoneAblSixteenFullGateTV$ \\
$n=16$ ($\chi=64$) & $\lambda = 0.0$ (Post-hoc $w \le 2$) & $\PoneAblSixteenZeroTV$          & $\PoneAblSixteenZeroSvN$ & $\mathbf{\PoneAblSixteenZeroDirTV}$& --- \\
$n=16$ ($\chi=64$) & Retrained $w \le 2$ (All-to-All)     & $\PoneAblSixteenRetAllTV$        & $\PoneAblSixteenRetAllSvN$& $\PoneAblSixteenRetAllDirTV$      & --- \\
$n=16$ ($\chi=64$) & Retrained $w \le 2$ (Lattice)        & $\PoneAblSixteenRetLatTV$        & $\PoneAblSixteenRetLatSvN$& $\PoneAblSixteenRetLatDirTV$      & --- \\
\bottomrule
\end{tabular}
\end{table}

Attenuating $\theta^{(3,4)}$ monotonically suppresses both bipartite entanglement and MPS truncation error across all lattice sizes. Removing higher-order hyperedges ($\lambda=0.0$) eliminates the long-range three- and four-body CNOT ladders and their sequential SVD projections, so that the gate-by-gate MPS error at half the full-rank cap ($\chi=32$, $n=12$) falls almost tenfold, to below $0.05$, while halving $\theta^{(3,4)}$ ($\lambda=0.5$) already brings the ensemble-mean direct TT-SVD error at a quarter of the full-rank cap ($\chi=64$) below this threshold at $n=16$ [Fig.~\ref{fig:quality}(b)]. Without retraining, however, setting $\lambda=0.0$ degrades Boltzmann accuracy heavily in Table~\ref{tab:ablation}: consistent with Eq.~\eqref{eq:zz_higher_order}, unconstrained MMD training co-adapts two-body and higher-order phases so that zeroing $w \in \{3,4\}$ breaks learned interference across overlapping supports.

Retraining pure pairwise ($w \le 2$) IQP models from scratch via deterministic exact-WHT MMD recovers most Boltzmann accuracy while substantially lowering entanglement entropy and qualifying bond dimensions at $n=12$ and $n=16$; at $n=8$, however, \texttt{Retrained $w \le 2$ (Lattice)} exhibits slightly larger direct $\chi^*_{\mathrm{TV}}$ and probe-$\chi$ \texttt{Direct TV} than the full $w \le 4$ circuit despite lower half-cut entropy (Table~\ref{tab:ablation} and Appendix Table~\ref{tab:retrained_w2_supp}). Because the full $w \le 4$ checkpoints used stochastic Monte Carlo MMD with constant learning rate whereas $w \le 2$ retraining used noiseless exact-WHT gradients with cosine annealing (Appendix~\ref{app:tost_spoofing}), the four-body ansatz's remaining advantage in exact Boltzmann accuracy is, if anything, underestimated.

\subsection{Entanglement Hierarchy and Multi-Generator Phase Coherence}

\begin{figure}[htbp]
    \centering
    \includegraphics[width=0.94\textwidth]{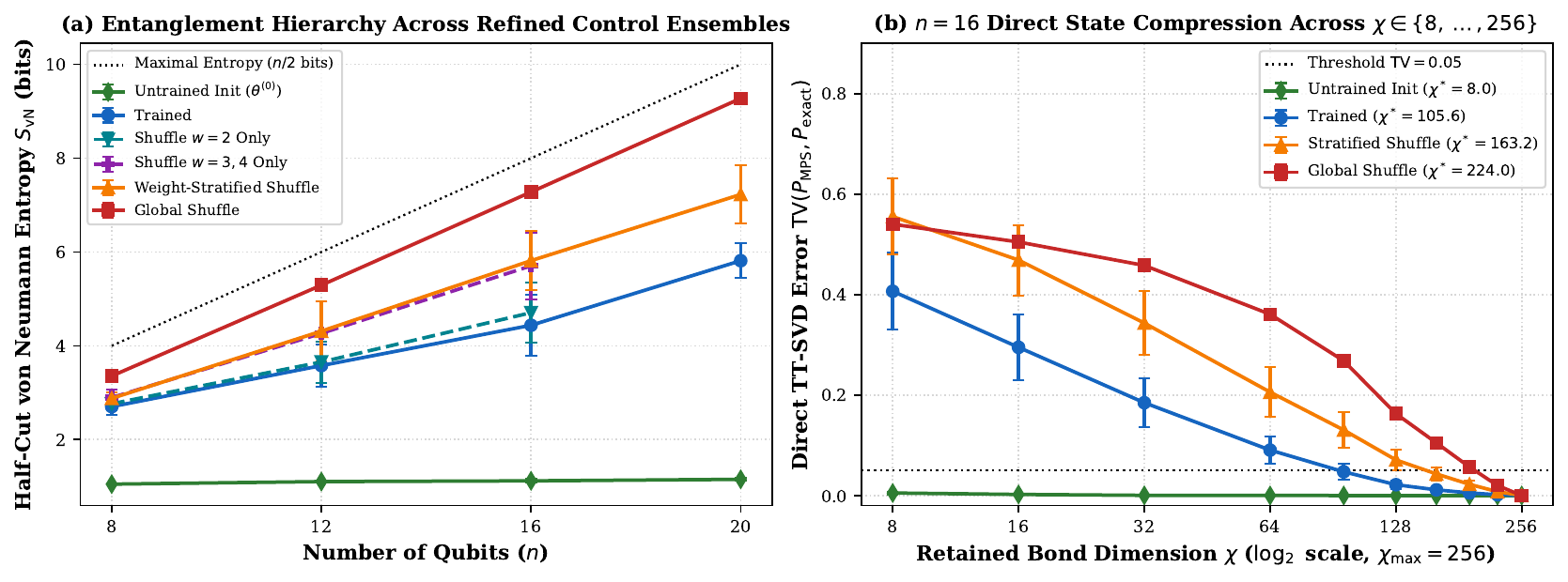}
    \caption{\textbf{Entanglement hierarchy and $n=16$ direct TT-SVD scaling.} (a) Half-cut $S_{\mathrm{vN}}$ across $n \in \{8, 12, 16, 20\}$ ($N=10$; $N=5$ at $n=20$; strict ordering holds on $\PoneStrictOrderSeeds/\PoneStrictOrderTotal$ seeds). (b) Direct TT-SVD error at $n=16$: at $\chi=128$, $\PoneDenseSixteenHalfCapTrQual/10$ trained seeds qualify ($\mathrm{TV} = \PoneDenseSixteenHalfCapTrTV$) versus $\PoneDenseSixteenHalfCapStQual/10$ stratified and $\PoneDenseSixteenHalfCapGlQual/10$ global controls.}
    \label{fig:schmidt}
\end{figure}

Extending the all-cut Schmidt spectrum analysis up to twenty qubits establishes an entanglement hierarchy separating initialized, trained, weight-stratified, and globally shuffled circuits. In the ensemble mean across every benchmark width $n \in \{8, 12, 16, 20\}$ (and strictly on $\PoneStrictOrderSeeds$ of $\PoneStrictOrderTotal$ individual seeds; Table~\ref{tab:dense_grid}, Fig.~\ref{fig:schmidt}(a)), half-cut von Neumann entropy obeys
\[
    S_{\mathrm{vN}}^{\mathrm{init}} < S_{\mathrm{vN}}^{\mathrm{train}} < S_{\mathrm{vN}}^{\mathrm{strat}} < S_{\mathrm{vN}}^{\mathrm{global}},
\]
with the central cut $c = n/2$ carrying nearly the largest entropy of all $n-1$ chain cuts. Classical training builds entanglement above the $1$-bit $|\mathrm{GHZ}_+\rangle$ initialization while keeping states far less entangled than weight-matched random hypergraphs.

Decomposing \texttt{Weight-Stratified Shuffled} into \texttt{Shuffle $w=2$ Only} and \texttt{Shuffle $w=3,4$ Only} in Fig.~\ref{fig:schmidt}(a) shows that permuting three- and four-body angles drives most of the entropy increase above \texttt{Trained}. Control checks confirm that cut-crossing squared parameter norms match closely between trained and weight-stratified circuits and that orienting the central cut along the shorter torus axis via column-major qubit ordering preserves the higher-order entanglement tail, consistent with \emph{multi-generator phase coherence} as the source of faster Schmidt decay (Appendix~\ref{app:contraction_checks}).

\subsection{Commuting Fast WHT Evaluation and Low-Rank Q-Tucker Synthesis}
\label{sec:qtucker_synth}

Because diagonal IQP phase gates mutually commute, exact statevectors at moderate widths ($n \le 20$) can be evaluated directly via the fast Walsh--Hadamard transform (WHT), the binary Fourier transform on $\{0,1\}^n$ computable deterministically in $O(n 2^n)$ butterfly operations without CNOT ladders. Direct TT-SVD first constructs this full $2^n$ statevector via fast WHT before sweeping SVDs, so it serves as an exact compressibility diagnostic rather than a scalable large-$n$ simulator, whereas fast WHT itself evaluates and samples circuits in milliseconds up to $n=16$ and remains feasible at $n=20$ (CPU microbenchmarks in Appendix~\ref{app:fwht_retrain}, Table~\ref{tab:fwht}). Passing these exact statevectors into iterative Tucker state-preparation compilation (\texttt{Q-Tucker}, via the \texttt{Q-Alchemy} SDK~\cite{Blank2026,QAlchemy2026}) tests whether faster singular-value decay also yields shallower state-preparation quantum circuits under pure-state fidelity-loss budgets $\epsilon_{\max} = 1 - |\langle\psi_{\mathrm{exact}}|\psi_{\mathrm{QA}}\rangle|^2$ (Table~\ref{tab:qalchemy}; detailed diagnostics in Appendix~\ref{app:supp_tables}, Table~\ref{tab:qalchemy_supp}).

\begin{table}[htbp]
\centering
\caption{Noiseless \texttt{Q-Tucker} (\texttt{Q-Alchemy}~\cite{Blank2026,QAlchemy2026}) synthesis over $N=10$ seeds at $n=8$ ($\PoneQANativeCXEight$ native CNOTs) and $n=12$ ($\PoneQANativeCXTwelve$ native CNOTs) for $\epsilon_{\max} \in \{0.05, 0.10\}$, reporting CNOTs and depth (mean $\pm$ SD) alongside ensemble-mean reduction $\langle C_{\mathrm{native}} / C_{\mathrm{QA}} \rangle$ and fidelity.}
\label{tab:qalchemy}
\footnotesize
\setlength{\tabcolsep}{5pt}
\begin{tabular}{llcccc}
\toprule
Size ($\epsilon_{\max}$) & Variant & CNOTs & Reduction & Circuit Depth & Fidelity \\
\midrule
$n=8$ ($0.05$)  & \textbf{Trained IQP} & $\mathbf{\PoneQAEightTightTrainedCX}$  & $\mathbf{\PoneQAEightTightTrainedRed\times}$  & $\mathbf{\PoneQAEightTightTrainedDep}$  & $\PoneQAEightTightTrainedFid$ \\
$n=8$ ($0.05$)  & Stratified Shuffled  & $\PoneQAEightTightStratCX$             & $\PoneQAEightTightStratRed\times$             & $\PoneQAEightTightStratDep$             & $\PoneQAEightTightStratFid$ \\
$n=8$ ($0.05$)  & Global Shuffled      & $\PoneQAEightTightGlobalCX$            & $\PoneQAEightTightGlobalRed\times$            & $\PoneQAEightTightGlobalDep$            & $\PoneQAEightTightGlobalFid$ \\
$n=8$ ($0.10$)  & \textbf{Trained IQP} & $\mathbf{\PoneQAEightLooseTrainedCX}$  & $\mathbf{\PoneQAEightLooseTrainedRed\times}$  & $\PoneQAEightLooseTrainedDep$           & $\PoneQAEightLooseTrainedFid$ \\
$n=8$ ($0.10$)  & Stratified Shuffled  & $\PoneQAEightLooseStratCX$             & $\PoneQAEightLooseStratRed\times$             & $\mathbf{\PoneQAEightLooseStratDep}$    & $\PoneQAEightLooseStratFid$ \\
$n=8$ ($0.10$)  & Global Shuffled      & $\PoneQAEightLooseGlobalCX$            & $\PoneQAEightLooseGlobalRed\times$            & $\PoneQAEightLooseGlobalDep$            & $\PoneQAEightLooseGlobalFid$ \\
\midrule
$n=12$ ($0.05$) & \textbf{Trained IQP} & $\mathbf{\PoneQATwelveTightTrainedCX}$ & $\mathbf{\PoneQATwelveTightTrainedRed\times}$ & $\mathbf{\PoneQATwelveTightTrainedDep}$ & $\PoneQATwelveTightTrainedFid$ \\
$n=12$ ($0.05$) & Stratified Shuffled  & $\PoneQATwelveTightStratCX$            & $\PoneQATwelveTightStratRed\times$            & $\PoneQATwelveTightStratDep$            & $\PoneQATwelveTightStratFid$ \\
$n=12$ ($0.05$) & Global Shuffled      & $\PoneQATwelveTightGlobalCX$           & $\PoneQATwelveTightGlobalRed\times$           & $\PoneQATwelveTightGlobalDep$           & $\PoneQATwelveTightGlobalFid$ \\
$n=12$ ($0.10$) & \textbf{Trained IQP} & $\mathbf{\PoneQATwelveLooseTrainedCX}$ & $\mathbf{\PoneQATwelveLooseTrainedRed\times}$ & $\mathbf{\PoneQATwelveLooseTrainedDep}$ & $\PoneQATwelveLooseTrainedFid$ \\
$n=12$ ($0.10$) & Stratified Shuffled  & $\PoneQATwelveLooseStratCX$            & $\PoneQATwelveLooseStratRed\times$            & $\PoneQATwelveLooseStratDep$            & $\PoneQATwelveLooseStratFid$ \\
$n=12$ ($0.10$) & Global Shuffled      & $\PoneQATwelveLooseGlobalCX$           & $\PoneQATwelveLooseGlobalRed\times$           & $\PoneQATwelveLooseGlobalDep$           & $\PoneQATwelveLooseGlobalFid$ \\
\bottomrule
\end{tabular}
\end{table}

At $n=8$, \texttt{Q-Tucker} synthesizes nearly all circuits below the generic $\sim 2^n$ CNOT count of arbitrary state preparation at $\epsilon_{\max}=0.05$ (aided on shuffled controls by the exact $\mathbb{Z}_2$ even-parity subspace) and reduces CNOT counts roughly five- to seven-fold at $\epsilon_{\max}=0.10$, although \texttt{Stratified Shuffled} attains slightly lower mean circuit depth than \texttt{Trained} at $n=8, \epsilon_{\max}=0.10$ (Table~\ref{tab:qalchemy}). Across three of the four $(n, \epsilon_{\max})$ settings, \texttt{Global Shuffled} uses fewer mean CNOTs than \texttt{Stratified Shuffled} because more stratified seeds miss the $\mathbb{Z}_2$ half-subspace parity compression threshold and fall back to near-full-rank ladders, inflating both mean CNOT count and variance (Appendix Table~\ref{tab:qalchemy_supp}); thus CNOT counts do not follow a monotone \texttt{Trained} $<$ \texttt{Stratified} $<$ \texttt{Global} ordering at $n=12$.

Cross-ensemble CNOT comparisons are also confounded by mismatched realized fidelity and by shuffle seeds that differ from the MPS benchmarks (Appendix~\ref{app:qual_synth}; Tables~\ref{tab:qalchemy} and~\ref{tab:qalchemy_supp}). At $n=12$ and $\epsilon_{\max}=0.05$, trained circuits attain the lowest CNOT count and depth while remaining below the $\mathrm{TV} \le 0.05$ accuracy threshold, whereas flat-spectrum random controls cannot be pruned within $\epsilon_{\max}$ and remain exact at unit fidelity. Relaxing the budget to $\epsilon_{\max}=0.10$ compresses trained $n=12$ checkpoints to roughly three-tenths of the native CNOT count, but the Born error then exceeds $\mathrm{TV} = 0.05$: an explicit accuracy--depth trade-off. $O(2^n)$ statevector compilation suits dense four-body circuits at moderate widths, not large-$n$ sparse circuits.

\section{Discussion and Conclusions}
\label{sec:discussion}

Judging classical simulability in a train-classically, deploy-quantumly workflow requires separating intrinsic quantum-state structure, tensor-network contraction mechanics, and randomized control design.

\paragraph{Final-state compressibility versus sequential contraction.}
Direct TT-SVD shows that MMD-trained Ising states, despite full numerical Schmidt rank, need smaller, though still exponentially growing, bond dimensions than weight- and pair-preserving controls, but far larger ones than the phase-free target (Table~\ref{tab:dense_grid}); \texttt{Q-Tucker} CNOT counts do not separate them consistently (Table~\ref{tab:qalchemy}). Gate-by-gate runtime parity arises because sequential truncations compound CNOT excursions and inter-gate projection errors up to the full-rank cap; such error accumulation is known for gate-by-gate MPS simulation~\cite{Zhou2020,Ayral2023}, and what is specific to IQP is its source in CNOT ladders for commuting weight-3 and weight-4 gates. In a six-site example, MPS surrogate training of a quantum generative model likewise converged smoothly once $\chi$ reached the target's bond dimension~\cite{BornUltimatum2025}.

\paragraph{Unconfounded controls and the higher-order accuracy--cost trade-off.}
Whenever data-dependent initialization sets single-qubit angles near $\pi/4$~\cite{RecioArmengol2025,Lerch2026}, global angle permutations convert local rotations into entangling multi-qubit gates; weight-stratified controls (and pair-preserving controls at $n=8$) are required for fair benchmarking. Causal ablations and converged pairwise retraining demonstrate that three- and four-body hyperedges co-adapt with two-body couplings to raise exact Boltzmann accuracy while driving sub-rank MPS truncation cost (Table~\ref{tab:ablation}). Under smooth Gaussian MMD, efficient classical models can nevertheless spoof low-weight moments, leaving open whether non-smoothed losses on selected moments with restricted access, which can be hard to match classically even at low order, could support a separation~\cite{Crognaletti2026}.

\paragraph{Classical simulation beyond 1D MPS.}
We report simulator-specific tensor-train ranks and contraction errors rather than claiming classical hardness from 1D MPS failure, because full tensor-network contraction optimizers~\cite{Gray2021cotengra} operate beyond 1D chains. Weight-truncated Pauli propagation~\cite{Angrisani2025} offers a strong observable-estimation baseline for locally scrambling or random-angle circuits, yet its guarantees do not cover full-state Born sampling of trained, correlated $R_Z$ IQP circuits, whose Pauli-$Z$ expectations are already classically estimable in polynomial time~\cite{VandenNest2011}. Our noiseless benchmarks must also be weighed against noisy-circuit simulability: unmitigated noisy IQP circuits become classically simulable~\cite{Bremner2017sparse}, also with MPS methods~\cite{ParkOh2025}, and noisy Pauli-path algorithms~\cite{Aharonov2023} indicate that hardware noise can render such circuits classically simulable, even though trained, non-anticoncentrated IQP states fall outside their random-gate assumptions.

\paragraph{Scope and limitations.}
Our benchmarks probe periodic two-dimensional ferromagnetic Ising models in the correlated paramagnetic phase ($T=3.0 > T_c \approx 2.27$) up to $n \le 20$ qubits; testing whether sub-rank direct TT-SVD compressibility breaks down near criticality ($T \approx T_c$) or in frustrated spin-glass instances ($J_{ij} \sim \pm 1$) remains open for future work. Two practical caveats also apply: sequential \texttt{Gate-MPS} runs were not executed for the sparse $w \le 2$ rows at $n=16$ (marked \textnormal{``---''} in Table~\ref{tab:ablation}), and the full $w \le 4$ checkpoints and retrained $w \le 2$ baselines differed in stochastic versus exact-WHT MMD optimizers. Generator order barely affects \texttt{Gate-MPS} (Appendix~\ref{app:contraction_checks}).

\section*{Acknowledgments}
Computations used Quimb~\cite{Gray2018}, Cotengra~\cite{Gray2021cotengra}, PennyLane, IQPopt~\cite{IQPopt2025}, Qiskit, Qibo, and the Q-Alchemy SDK~\cite{Blank2026,QAlchemy2026}. This work was supported by the German Federal Ministry of Research, Technology and Space within the funding program ``Application oriented quantum computing'' under Contract No.~13N17159.

\paragraph{Declaration of AI use.}
Claude (Opus 5.5, Anthropic) was used to generate and debug the Python code for the IQP training, the exact Boltzmann baselines, the MPS and TT-SVD simulations, the ablations, and the statistical analysis; to run these scripts; to help derive and check the proofs in Appendix~\ref{app:proofs}; to check the numbers in the text against the result files and the statements attributed to other papers against their text; and to draft and revise the text, including scientific claims, conclusions, and explanations. Gemini (Argon and Carbon, Google) was used to help write and test code and to draft and edit text. The author directed this use and verified its output.

\section*{Data and Code Availability}
The two-dimensional Ising benchmark datasets, trained parameter checkpoints, exact simulation and tensor-network audit scripts, and figure-generation code supporting this study will be available via Zenodo after publication. All numerical tables are generated directly from archived JSON outputs, and automated tests trace every reported number to its source file.

\appendix

\section{Elementary Proofs and Algebraic Details}
\label{app:proofs}

\subsection{Initial Two-Point Correlator Factorization \texorpdfstring{[Eq.~\eqref{eq:zz_init}, $n \ge 3$]}{[Eq. (5), n >= 3]}}

When $\theta_k = 0$ for all $|S_k| \ge 2$, the initial state of Eq.~\eqref{eq:ghz_form} is $|\psi_0\rangle = U_1 |\mathrm{GHZ}_+\rangle$ with $U_1 = \bigotimes_{q=0}^{n-1} \exp(-i\theta_q^{(0)} X_q)$. For any single qubit $q$, Euler's identity $\exp(-2i\theta_q^{(0)} X_q) = \cos(2\theta_q^{(0)})\,I - i\sin(2\theta_q^{(0)})\,X_q$ together with $X_q Z_q = -Z_q X_q$ and $Z_q X_q = i Y_q$ yields the Heisenberg conjugation
\begin{equation}
    e^{i\theta_q^{(0)} X_q} Z_q e^{-i\theta_q^{(0)} X_q} = Z_q e^{-2i\theta_q^{(0)} X_q} = \cos\!\bigl(2\theta_q^{(0)}\bigr) Z_q + \sin\!\bigl(2\theta_q^{(0)}\bigr) Y_q.
    \label{eq:app_pauli_conj}
\end{equation}
For two distinct qubits $i \neq j$, single-qubit factors outside $\{i,j\}$ cancel in $U_1^\dagger Z_i Z_j U_1$, leaving four Pauli terms:
\begin{align*}
    U_1^\dagger Z_i Z_j U_1 &= \cos\!\bigl(2\theta_i^{(0)}\bigr)\cos\!\bigl(2\theta_j^{(0)}\bigr) Z_i Z_j + \cos\!\bigl(2\theta_i^{(0)}\bigr)\sin\!\bigl(2\theta_j^{(0)}\bigr) Z_i Y_j \\
    &\quad + \sin\!\bigl(2\theta_i^{(0)}\bigr)\cos\!\bigl(2\theta_j^{(0)}\bigr) Y_i Z_j + \sin\!\bigl(2\theta_i^{(0)}\bigr)\sin\!\bigl(2\theta_j^{(0)}\bigr) Y_i Y_j.
\end{align*}

On $|\mathrm{GHZ}_+\rangle = (|0\rangle^{\otimes n} + |1\rangle^{\otimes n})/\sqrt{2}$, we have $\langle \mathrm{GHZ}_+ | Z_i Z_j | \mathrm{GHZ}_+ \rangle = \frac{1}{2}(1 + (-1)^2) = 1$, while $Z_i Y_j$ and $Y_i Z_j$ flip a single spin and therefore have zero overlap with both $|0\rangle^{\otimes n}$ and $|1\rangle^{\otimes n}$. Applying $Y_i Y_j$ to $|0\rangle^{\otimes n}$ flips exactly qubits $i$ and $j$ (up to sign $-1$): for $n \ge 3$, at least one spectator qubit stays in $|0\rangle$, so $\langle 1^{\otimes n} | Y_i Y_j | 0^{\otimes n} \rangle = 0$ and $\langle \mathrm{GHZ}_+ | Y_i Y_j | \mathrm{GHZ}_+ \rangle = 0$, proving Eq.~\eqref{eq:zz_init}. At $n = 2$, flipping both qubits maps $|0\rangle^{\otimes 2} \mapsto -|1\rangle^{\otimes 2}$ and $|1\rangle^{\otimes 2} \mapsto -|0\rangle^{\otimes 2}$, yielding $\langle \mathrm{GHZ}_+ | Y_0 Y_1 | \mathrm{GHZ}_+ \rangle = -1$ and $\langle Z_0 Z_1 \rangle_0 = \cos(2\theta_0^{(0)} + 2\theta_1^{(0)})$.

\subsection{Anticommuting Reduction \texorpdfstring{[Eq.~\eqref{eq:zz_higher_order}]}{[Eq. (11)]}}

Write $U_X(\bm{\theta}) = \prod_{k=1}^M \exp(-i\theta_k X_{S_k})$ so that the pairwise spin correlator takes the form
\[
    \langle Z_i Z_j \rangle = \langle \mathrm{GHZ}_+ | U_X(\bm{\theta})^\dagger Z_i Z_j U_X(\bm{\theta}) | \mathrm{GHZ}_+ \rangle,
\]
where each Pauli string satisfies $X_{S_k} (Z_i Z_j) = (-1)^{|S_k \cap \{i,j\}|} (Z_i Z_j) X_{S_k}$. Commuting $Z_i Z_j$ leftward past $U_X(\bm{\theta})^\dagger$ gives, for each term $k$,
\[
    e^{+i\theta_k X_{S_k}} (Z_i Z_j) e^{-i\theta_k X_{S_k}} = \begin{cases}
        Z_i Z_j, & |S_k \cap \{i,j\}| \text{ even}, \\
        Z_i Z_j \exp(-2i\theta_k X_{S_k}), & |S_k \cap \{i,j\}| \text{ odd } (k \in \mathcal{A}_{ij}),
    \end{cases}
\]
canceling all commuting factors and proving Eq.~\eqref{eq:zz_higher_order}.

\subsection{Complementary Four-Body Symmetry Pairs at \texorpdfstring{$n=8$}{n=8}}
\label{app:n8_pairs}

For any subset $S \subseteq \{0,\dots,n-1\}$ with complement $\bar{S} = \{0,\dots,n-1\}\setminus S$, the stabilizer identity $X^{\otimes n}|\mathrm{GHZ}_+\rangle = |\mathrm{GHZ}_+\rangle$ implies $X_{\bar{S}}|\mathrm{GHZ}_+\rangle = X_S X^{\otimes n}|\mathrm{GHZ}_+\rangle = X_S|\mathrm{GHZ}_+\rangle$. Because every generator $X_{S_k}$ commutes with $X^{\otimes n}$, the phase terms $\theta_S X_S$ and $\theta_{\bar{S}} X_{\bar{S}}$ act identically on $|\mathrm{GHZ}_+\rangle$ and enter Eq.~\eqref{eq:ghz_form} strictly through their angle sum $\theta_S + \theta_{\bar{S}}$.

Within the rank-$4$ hypergraph ansatz ($|S| \le 4$), a complement satisfies $n - |S| \le 4$ solely at $n=8$ and $|S|=4$ across our benchmark widths $n \in \{8, 12, 16, 20\}$. The $\binom{8}{4} = 70$ four-body generators therefore collapse into $35$ complementary pairs $\{S, \bar{S}\}$, reducing the $162$ total terms at $n=8$ to $127$ independent degrees of freedom (whereas for $n \ge 12$, every complement has weight $n - w \ge 8$ outside the ansatz). At $n=8$, we therefore evaluate a pair-preserving \textbf{Quotient Stratified Shuffled} control that permutes the $35$ four-body pair sums intact alongside standard weight-stratified shuffling.

\subsection{Single-Cut vs.\ Multi-Cut TT-SVD Truncation Bounds \texorpdfstring{[Eq.~\eqref{eq:tv_upper_bound}]}{[Eq. (6)]}}

Let $|\psi\rangle = \sum_{j \ge 1} \lambda_{c,j} |u_j\rangle |v_j\rangle$ be the Schmidt decomposition across cut $c$ with $\sum_{j \ge 1} \lambda_{c,j}^2 = 1$, and set $\epsilon_c(\chi) = \sum_{j > \chi} \lambda_{c,j}^2$. Retaining the leading $\chi$ singular values and renormalizing gives $|\phi_\chi\rangle = (1 - \epsilon_c(\chi))^{-1/2} \sum_{j=1}^\chi \lambda_{c,j} |u_j\rangle |v_j\rangle$, so $|\langle \psi | \phi_\chi \rangle|^2 = 1 - \epsilon_c(\chi)$. By the pure-state trace-distance identity $T(|\psi\rangle, |\phi_\chi\rangle) = \sqrt{1 - |\langle\psi|\phi_\chi\rangle|^2} = \sqrt{\epsilon_c(\chi)}$ and monotonicity of trace distance under computational-basis measurement, $\mathrm{TV}(P_\psi, P_{\phi_\chi}) \le T(|\psi\rangle, |\phi_\chi\rangle) = \sqrt{\epsilon_c(\chi)}$, establishing Eq.~\eqref{eq:tv_upper_bound}.

In sequential $(n-1)$-cut TT-SVD~\cite{Oseledets2011}, orthogonal projections are applied across cuts $c = 1, \dots, n-1$ in turn; by Oseledets' approximation theorem, the unnormalized tensor-train state $|\tilde{\psi}_\chi\rangle$ obeys $\||\psi\rangle - |\tilde{\psi}_\chi\rangle\|_2 \le \sqrt{\sum_{c=1}^{n-1} \epsilon_c(\chi)}$. Renormalizing $|\hat{\psi}_\chi\rangle = |\tilde{\psi}_\chi\rangle / \||\tilde{\psi}_\chi\rangle\|_2$ and using nested-projector orthogonality ($\langle\psi - \tilde{\psi}_\chi|\tilde{\psi}_\chi\rangle = 0$) gives $1 - |\langle\psi|\hat{\psi}_\chi\rangle|^2 = \||\psi\rangle - |\tilde{\psi}_\chi\rangle\|_2^2$, yielding $\mathrm{TV}(P_\psi, P_{\hat{\psi}_\chi}) \le \sqrt{\sum_{c=1}^{n-1} \epsilon_c(\chi)}$.

\section{Supplementary Methods, Controls, and Diagnostic Tables}
\label{app:supp_tables}

\subsection{Protocol Grid and Runtime Equivalence Test}
\label{app:tost_spoofing}

The periodic two-dimensional ferromagnetic Ising benchmarks use tori of dimensions $2\times 4$ ($|\mathcal{E}|=12$ edges) at $n=8$, $3\times 4$ ($|\mathcal{E}|=24$) at $n=12$, $4\times 4$ ($|\mathcal{E}|=32$) at $n=16$, and $4\times 5$ ($|\mathcal{E}|=40$) at $n=20$. Primary results average over $N=10$ seeds (with $N=5$ seeds for $n=20$ spectral evaluations and expensive $n=12$ gate-by-gate sweeps). Rank-$4$ checkpoints are trained via stochastic Monte Carlo MMD with constant Adam learning rate up to $10000$ steps under \texttt{convergence\_interval=500} early stopping (converging in $\PoneTrainStepsMin$--$\PoneTrainStepsMax$ steps across all checkpoints), whereas pure pairwise ($w \le 2$) baselines use deterministic exact-WHT MMD gradients with cosine-annealed learning rates for $2500$ steps.

Paired trained-to-global-shuffled runtime ratios $R_s = T_{\mathrm{trained}}^{(s)} / T_{\mathrm{control}}^{(s)}$ of gate-by-gate MPS contraction at qualifying $\chi$ ($N=20$ pairs over $n \in \{8, 12\}$) have geometric mean $R_{\mathrm{GM}} = \PoneRGMOverall$; Schuirmann's two one-sided tests (TOST)~\cite{Schuirmann1987} on $\ln R_s$ confirm equivalence within the margin $[0.80, 1.25]$ for this control and for the stratified and quotient-stratified controls at $n=8$ ($p_{\mathrm{TOST}} \le \PoneTOSTMaxControlP$), as identical contraction graphs imply.

\subsection{Contraction Mechanics, Cut-Crossing Norms, and Qubit Ordering}
\label{app:contraction_checks}

To separate intra-gate CNOT-ladder entanglement excursions from inter-gate projection accumulation (Section~\ref{sec:dense_mps}), we implemented a live \textbf{block-gate MPS contractor} using Quimb's raw multi-site contraction (\texttt{apply\_gate\_raw}). Each $w$-qubit diagonal rotation $\exp(-i\theta_k Z_{S_k})$ is applied as a single $2^w \times 2^w$ tensor operator without CNOT ladders prior to truncating to bond dimension $\chi$. Removing CNOT ladders cuts sequential sub-rank total variation error roughly in half at both $n=8$ and $n=12$, yet sequential projections across the remaining three- and four-body hyperedges keep block-gate contraction well above single-shot direct TT-SVD (Table~\ref{tab:block_mps}). Replacing the fixed \texttt{IQPopt} generator order (by weight, then lexicographically) with local-first, nonlocal-first, or random orders at $n=8$ keeps trained-circuit \texttt{Gate-MPS} error at $\chi=10$ within $\PoneOrderTrMinTV$--$\PoneOrderTrMaxTV$ (fixed: $\PoneOrderTrIqpoptTV$) and all mean qualifying caps at $\ge \PoneOrderChiMin$ of $16$, far above direct TT-SVD ($\PoneOrderTrDirChi$).

\begin{table}[htbp]
\centering
\caption{Sub-rank distribution error $\mathrm{TV}(P_{\mathrm{MPS}}, P_{\mathrm{exact}})$ comparing CNOT-decomposed \texttt{Gate-MPS}, CNOT-free multi-site \texttt{Block-Gate MPS}, and single-shot \texttt{Direct TT-SVD} on matched trained checkpoints ($N=10$ at $n=8$; $N=5$ at $n=12$).}
\label{tab:block_mps}
\footnotesize
\setlength{\tabcolsep}{6pt}
\begin{tabular}{lccc}
\toprule
Size ($\chi$, Seeds) & CNOT-Ladder Gate-MPS $\mathrm{TV}$ & Block-Gate MPS $\mathrm{TV}$ & Direct TT-SVD $\mathrm{TV}$ \\
\midrule
$n=8$ ($\chi=8$, $N=10$)   & $\PoneBlockEightLadderTV$  & $\PoneBlockEightTV$  & $\PoneBlockEightDirTV$ \\
$n=12$ ($\chi=32$, $N=5$)  & $\PoneBlockTwelveLadderTV$ & $\PoneBlockTwelveTV$ & $\PoneBlockTwelveDirTV$ \\
\bottomrule
\end{tabular}
\end{table}

Two additional structural checks are consistent with faster singular-value decay in trained models reflecting multi-generator phase coherence rather than simple parameter sparsity or lattice indexing. First, although connected lattice triples carry larger mean parameter magnitudes than disconnected triples, the total cut-crossing squared parameter norm $\sum_{S_k \text{ crosses cut}} \theta_k^2$ is closely matched between trained and weight-stratified circuits and is inflated only by global shuffling. Second, while all main benchmarks index qubits in row-major one-dimensional order, orienting the central cut along the shorter torus axis via column-major ordering on rectangular $3\times 4$ lattices ($N=5$ seeds) modestly lowers half-cut entropy without removing the higher-order entanglement tail.

\subsection{CPU Simulation Microbenchmarks and Pairwise Retraining Sub-Variants}
\label{app:fwht_retrain}
\label{sec:fwht_sim}

Embedding the $M(n)$ diagonal angles into a $2^n$ Walsh spectrum and applying three butterfly fast WHT passes evaluates the exact statevector in $O(n 2^n)$ operations and $O(2^n)$ memory, avoiding intermediate CNOT decompositions; Table~\ref{tab:fwht} also times direct TT-SVD preparation at each seed's known qualifying cap $\chi^*_{\mathrm{TV}}$ (excluding grid-search discovery cost). In the \texttt{Gate-MPS} rows of Table~\ref{tab:fwht}, state-preparation time and mean $\mathrm{TV}$ are live Quimb \texttt{CircuitMPS} measurements, whereas vectorized $10^4$-shot sampling times and tensor footprints are evaluated on canonical direct TT-SVD cores constructed at the matched realized bond dimension $\chi$. Exact fast WHT completes evaluation and sampling in milliseconds up to $n=16$ (Table~\ref{tab:fwht}) and remains feasible at $n=20$ despite asymptotic $O(n 2^n)$ scaling.

\begin{table}[htbp]
\centering
\caption{Single-thread CPU benchmark ($N=10$ seeds) comparing Exact WHT, Direct TT-SVD (timed at known per-seed $\chi^*_{\mathrm{TV}}$, excluding grid search), and \texttt{Gate-MPS}. For \texttt{Gate-MPS}, prep time and mean $\mathrm{TV}$ are live \texttt{CircuitMPS} runs while $10^4$-shot sampling and footprint use matched-$\chi$ canonical TT-SVD cores.}
\label{tab:fwht}
\footnotesize
\setlength{\tabcolsep}{5pt}
\begin{tabular}{llcccc}
\toprule
Size & Simulation Method & Prep Time [s] & $10^4$-Shot Sample [ms] & Footprint [KB] & Mean $\mathrm{TV}$ \\
\midrule
$n=8$  & Exact WHT                        & $\PoneBenchEightFWHTPrepS$   & $\PoneBenchEightFWHTSamp$    & $\PoneBenchEightFWHTMemKB$   & $0.0000$ \\
$n=8$  & Direct TT-SVD                    & $\PoneBenchEightTTPrepS$     & $\PoneBenchEightTTSamp$      & $\PoneBenchEightTTMemKB$     & $\PoneBenchEightTTTVMean$ \\
$n=8$  & Gate-MPS ($\chi=16$)             & $\PoneBenchEightGateCompS$   & $\PoneBenchEightGateCanonMs$ & $\PoneBenchEightGateMemKB$   & $\PoneBenchEightGateTVMean$ \\
\midrule
$n=12$ & Exact WHT                        & $\PoneBenchTwelveFWHTPrepS$  & $\PoneBenchTwelveFWHTSamp$   & $\PoneBenchTwelveFWHTMemKB$  & $0.0000$ \\
$n=12$ & Direct TT-SVD                    & $\PoneBenchTwelveTTPrepS$    & $\PoneBenchTwelveTTSamp$     & $\PoneBenchTwelveTTMemKB$    & $\PoneBenchTwelveTTTVMean$ \\
$n=12$ & Gate-MPS ($\chi=64$)             & $\PoneBenchTwelveGateCompS$  & $\PoneBenchTwelveGateCanonMs$& $\PoneBenchTwelveGateMemKB$  & $\PoneBenchTwelveGateTVMean$ \\
\midrule
$n=16$ & Exact WHT                        & $\PoneBenchSixteenFWHTPrepS$ & $\PoneBenchSixteenFWHTSamp$  & $\PoneBenchSixteenFWHTMemKB$ & $0.0000$ \\
$n=16$ & Direct TT-SVD                    & $\PoneBenchSixteenTTPrepS$   & $\PoneBenchSixteenTTSamp$    & $\PoneBenchSixteenTTMemKB$   & $\PoneBenchSixteenTTTVMean$ \\
$n=16$ & Gate-MPS ($\chi=64$, uncert.)    & $\PoneBenchSixteenGateCompS$ & $\PoneBenchSixteenGateCanonMs$& $\PoneBenchSixteenGateMemKB$& $\PoneBenchSixteenGateTVMean$ \\
\bottomrule
\end{tabular}
\end{table}

For the pairwise retraining baseline in Section~\ref{sec:ablation_spectra} (training details in Appendix~\ref{app:tost_spoofing}), qualifying bond caps $\chi^*_{\mathrm{TV}}$ of the \texttt{All-to-All} and \texttt{Lattice} variants were evaluated on the complete integer grid $\{4,\dots,16\}$ at $n=8$ and on matched finer grids reaching $2^{n/2}$ at $n \in \{12, 16\}$ (Table~\ref{tab:retrained_w2_supp}). Dense two-body connectivity slightly improves Boltzmann accuracy relative to lattice-only connectivity, whereas restricting couplings to the oracle torus edges suppresses gate-by-gate MPS error further (Table~\ref{tab:ablation}).

\begin{table}[htbp]
\centering
\caption{Supplementary diagnostics for from-scratch pairwise ($w \le 2$) IQP models converged over $2500$ exact-WHT Adam steps ($N=10$ seeds), listing parameter counts, ensemble-mean train $\mathrm{MMD}^2$ ($\times 10^{-3}$) and $S_{\mathrm{vN}}$, and qualifying bond caps $\chi^*_{\mathrm{TV}}$ (mean $\pm$ SD, full matched grids up to $2^{n/2}$).}
\label{tab:retrained_w2_supp}
\footnotesize
\setlength{\tabcolsep}{5pt}
\begin{tabular}{llcccc}
\toprule
Size & Retrained Ansatz & Params & Train $\mathrm{MMD}^2$ ($\times 10^{-3}$) & $S_{\mathrm{vN}}$ [bits] & Direct $\chi^*_{\mathrm{TV}}$ \\
\midrule
$n=8$  & Retrained $w \le 2$ (All-to-All) & $\PoneAblEightRetAllParams$   & $\PoneAblEightRetAllTrainMMD$   & $\PoneAblEightRetAllSvN$   & $\PoneAblEightRetAllChiFull$ \\
$n=8$  & Retrained $w \le 2$ (Lattice)    & $\PoneAblEightRetLatParams$   & $\PoneAblEightRetLatTrainMMD$   & $\PoneAblEightRetLatSvN$   & $\PoneAblEightRetLatChiFull$ \\
\midrule
$n=12$ & Retrained $w \le 2$ (All-to-All) & $\PoneAblTwelveRetAllParams$  & $\PoneAblTwelveRetAllTrainMMD$  & $\PoneAblTwelveRetAllSvN$  & $\PoneAblTwelveRetAllChiFull$ \\
$n=12$ & Retrained $w \le 2$ (Lattice)    & $\PoneAblTwelveRetLatParams$  & $\PoneAblTwelveRetLatTrainMMD$  & $\PoneAblTwelveRetLatSvN$  & $\PoneAblTwelveRetLatChiFull$ \\
\midrule
$n=16$ & Retrained $w \le 2$ (All-to-All) & $\PoneAblSixteenRetAllParams$ & $\PoneAblSixteenRetAllTrainMMD$ & $\PoneAblSixteenRetAllSvN$ & $\PoneAblSixteenRetAllChiFull$ \\
$n=16$ & Retrained $w \le 2$ (Lattice)    & $\PoneAblSixteenRetLatParams$ & $\PoneAblSixteenRetLatTrainMMD$ & $\PoneAblSixteenRetLatSvN$ & $\PoneAblSixteenRetLatChiFull$ \\
\bottomrule
\end{tabular}
\end{table}

\subsection{Supplementary Control, Qualification, and Synthesis Tables}
\label{app:qual_synth}

In the \texttt{Q-Alchemy} audit (Tables~\ref{tab:qalchemy} and~\ref{tab:qalchemy_supp}), shuffled control circuits used per-instance shuffle seeds $\text{seed} = 100 + s$ (for confirmatory seed $s \in \{1,\dots,10\}$) rather than the fixed shuffle seed $101$ used in the primary MPS benchmarks.

\begin{table}[htbp]
\centering
\caption{Supplementary generative quality for partial-weight (\texttt{Shuffle $w=2$ Only}, \texttt{Shuffle $w=3,4$ Only}) and pair-preserving ($n=8$ \texttt{Quotient Stratified}) controls across $N=10$ seeds, showing $\mathrm{TV}_{\mathrm{Ising}}$ (mean $\pm$ SD) alongside ensemble-mean $\text{Test }\mathrm{MMD}^2$ ($\times 10^{-3}$) and $\mathrm{MAE}_{ZZ}$.}
\label{tab:quality_controls_supp}
\footnotesize
\setlength{\tabcolsep}{6pt}
\begin{tabular}{llccc}
\toprule
Size & Control Variant & $\mathrm{TV}_{\mathrm{Ising}}$ & Test $\mathrm{MMD}^2$ ($\times 10^{-3}$) & $\mathrm{MAE}_{ZZ}$ \\
\midrule
$n=8$  & Shuffle $w=2$ Only   & $\PoneQualEightShufTwoTV$        & $\PoneQualEightShufTwoMMD$        & $\PoneQualEightShufTwoMAE$ \\
$n=8$  & Shuffle $w=3,4$ Only & $\PoneQualEightShufThreeFourTV$  & $\PoneQualEightShufThreeFourMMD$  & $\PoneQualEightShufThreeFourMAE$ \\
$n=8$  & Quotient Stratified  & $\PoneQualEightQuotTV$           & $\PoneQualEightQuotMMD$           & $\PoneQualEightQuotMAE$ \\
\midrule
$n=12$ & Shuffle $w=2$ Only   & $\PoneQualTwelveShufTwoTV$       & $\PoneQualTwelveShufTwoMMD$       & $\PoneQualTwelveShufTwoMAE$ \\
$n=12$ & Shuffle $w=3,4$ Only & $\PoneQualTwelveShufThreeFourTV$ & $\PoneQualTwelveShufThreeFourMMD$ & $\PoneQualTwelveShufThreeFourMAE$ \\
\midrule
$n=16$ & Shuffle $w=2$ Only   & $\PoneQualSixteenShufTwoTV$      & $\PoneQualSixteenShufTwoMMD$      & $\PoneQualSixteenShufTwoMAE$ \\
$n=16$ & Shuffle $w=3,4$ Only & $\PoneQualSixteenShufThreeFourTV$& $\PoneQualSixteenShufThreeFourMMD$& $\PoneQualSixteenShufThreeFourMAE$ \\
\bottomrule
\end{tabular}
\end{table}

\begin{table}[htbp]
\centering
\caption{Supplementary direct TT-SVD qualification diagnostics across $N=10$ seeds, comparing distribution caps $\chi^*_{\mathrm{TV}}$ ($\mathrm{TV} \le 0.05$) and fidelity caps $\chi^*_{\mathcal{F}}$ ($\mathcal{F}_{\mathrm{exact}} \ge 0.99$, both mean $\pm$ SD) alongside probe-$\chi$ qualifying seed counts (lowest post-training values in bold).}
\label{tab:dense_grid_fidelity}
\footnotesize
\setlength{\tabcolsep}{6pt}
\begin{tabular}{llccc}
\toprule
Size (Probe $\chi$) & Circuit Variant & Direct $\chi^*_{\mathrm{TV}}$ & Direct $\chi^*_{\mathcal{F}}$ & Qualifying Seeds (of $10$) \\
\midrule
$n=8$ ($\chi=8$)   & Untrained Init      & $\PoneDenseEightInitChiTV$             & $\PoneDenseEightInitChiFid$             & $\PoneDenseEightInitQual$ \\
$n=8$ ($\chi=10$)  & \textbf{Trained IQP}& $\mathbf{\PoneDenseEightTrainedChiTV}$ & $\mathbf{\PoneDenseEightTrainedChiFid}$ & $\PoneDenseEightTrainedQual$ \\
$n=8$ ($\chi=10$)  & Stratified Shuffled & $\PoneDenseEightStratChiTV$            & $\PoneDenseEightStratChiFid$            & $\PoneDenseEightStratQual$ \\
$n=8$ ($\chi=10$)  & Quotient Stratified & $\PoneDenseEightQuotChiTV$             & $\PoneDenseEightQuotChiFid$             & $\PoneDenseEightQuotQual$ \\
$n=8$ ($\chi=10$)  & Global Shuffled     & $\PoneDenseEightGlobalChiTV$           & $\PoneDenseEightGlobalChiFid$           & $\PoneDenseEightGlobalQual$ \\
\midrule
$n=12$ ($\chi=32$) & Untrained Init      & $\PoneDenseTwelveInitChiTV$             & $\PoneDenseTwelveInitChiFid$             & $\PoneDenseTwelveInitQual$ \\
$n=12$ ($\chi=32$) & \textbf{Trained IQP}& $\mathbf{\PoneDenseTwelveTrainedChiTV}$ & $\mathbf{\PoneDenseTwelveTrainedChiFid}$ & $\PoneDenseTwelveTrainedQual$ \\
$n=12$ ($\chi=32$) & Stratified Shuffled & $\PoneDenseTwelveStratChiTV$            & $\PoneDenseTwelveStratChiFid$            & $\PoneDenseTwelveStratQual$ \\
$n=12$ ($\chi=32$) & Global Shuffled     & $\PoneDenseTwelveGlobalChiTV$           & $\PoneDenseTwelveGlobalChiFid$           & $\PoneDenseTwelveGlobalQual$ \\
\midrule
$n=16$ ($\chi=64$) & Untrained Init      & $\PoneDenseSixteenInitChiTV$             & $\PoneDenseSixteenInitChiFid$             & $\PoneDenseSixteenInitQual$ \\
$n=16$ ($\chi=64$) & \textbf{Trained IQP}& $\mathbf{\PoneDenseSixteenTrainedChiTV}$ & $\mathbf{\PoneDenseSixteenTrainedChiFid}$ & $\PoneDenseSixteenTrainedQual$ \\
$n=16$ ($\chi=64$) & Stratified Shuffled & $\PoneDenseSixteenStratChiTV$            & $\PoneDenseSixteenStratChiFid$            & $\PoneDenseSixteenStratQual$ \\
$n=16$ ($\chi=64$) & Global Shuffled     & $\PoneDenseSixteenGlobalChiTV$           & $\PoneDenseSixteenGlobalChiFid$           & $\PoneDenseSixteenGlobalQual$ \\
\bottomrule
\end{tabular}
\end{table}

\begin{table}[htbp]
\centering
\caption{Supplementary \texttt{Q-Tucker} (\texttt{Q-Alchemy}~\cite{Blank2026,QAlchemy2026}) diagnostics over $N=10$ seeds (\texttt{iterative\_tucker} ran on all $n=12$ seeds; \texttt{Compressed Seeds} counts iterative runs below the full-rank CNOT floor), reporting CNOTs (mean $\pm$ SD) and ensemble-mean fidelity and Born $\mathrm{TV}$.}
\label{tab:qalchemy_supp}
\footnotesize
\setlength{\tabcolsep}{5pt}
\begin{tabular}{llcccc}
\toprule
Size ($\epsilon_{\max}$) & Variant & Compressed Seeds & CNOTs & Fidelity & Born $\mathrm{TV}$ \\
\midrule
$n=8$ ($0.05$)  & \textbf{Trained IQP} & $\mathbf{\PoneQAEightTightTrainedComp}$  & $\mathbf{\PoneQAEightTightTrainedCX}$  & $\PoneQAEightTightTrainedFid$  & $\PoneQAEightTightTrainedTV$ \\
$n=8$ ($0.05$)  & Stratified Shuffled  & $\PoneQAEightTightStratComp$             & $\PoneQAEightTightStratCX$             & $\PoneQAEightTightStratFid$    & $\PoneQAEightTightStratTV$ \\
$n=8$ ($0.05$)  & Global Shuffled      & $\PoneQAEightTightGlobalComp$            & $\PoneQAEightTightGlobalCX$            & $\PoneQAEightTightGlobalFid$   & $\PoneQAEightTightGlobalTV$ \\
$n=8$ ($0.10$)  & \textbf{Trained IQP} & $\mathbf{\PoneQAEightLooseTrainedComp}$  & $\mathbf{\PoneQAEightLooseTrainedCX}$  & $\PoneQAEightLooseTrainedFid$  & $\PoneQAEightLooseTrainedTV$ \\
$n=8$ ($0.10$)  & Stratified Shuffled  & $\PoneQAEightLooseStratComp$             & $\PoneQAEightLooseStratCX$             & $\PoneQAEightLooseStratFid$    & $\PoneQAEightLooseStratTV$ \\
$n=8$ ($0.10$)  & Global Shuffled      & $\PoneQAEightLooseGlobalComp$            & $\PoneQAEightLooseGlobalCX$            & $\PoneQAEightLooseGlobalFid$   & $\PoneQAEightLooseGlobalTV$ \\
\midrule
$n=12$ ($0.05$) & \textbf{Trained IQP} & $\mathbf{\PoneQATwelveTightTrainedComp}$ & $\mathbf{\PoneQATwelveTightTrainedCX}$ & $\PoneQATwelveTightTrainedFid$ & $\PoneQATwelveTightTrainedTV$ \\
$n=12$ ($0.05$) & Stratified Shuffled  & $\PoneQATwelveTightStratComp$            & $\PoneQATwelveTightStratCX$            & $\PoneQATwelveTightStratFid$   & $\PoneQATwelveTightStratTV$ \\
$n=12$ ($0.05$) & Global Shuffled      & $\PoneQATwelveTightGlobalComp$           & $\PoneQATwelveTightGlobalCX$           & $\PoneQATwelveTightGlobalFid$  & $\PoneQATwelveTightGlobalTV$ \\
$n=12$ ($0.10$) & \textbf{Trained IQP} & $\mathbf{\PoneQATwelveLooseTrainedComp}$ & $\mathbf{\PoneQATwelveLooseTrainedCX}$ & $\PoneQATwelveLooseTrainedFid$ & $\PoneQATwelveLooseTrainedTV$ \\
$n=12$ ($0.10$) & Stratified Shuffled  & $\PoneQATwelveLooseStratComp$            & $\PoneQATwelveLooseStratCX$            & $\PoneQATwelveLooseStratFid$   & $\PoneQATwelveLooseStratTV$ \\
$n=12$ ($0.10$) & Global Shuffled      & $\PoneQATwelveLooseGlobalComp$           & $\PoneQATwelveLooseGlobalCX$           & $\PoneQATwelveLooseGlobalFid$  & $\PoneQATwelveLooseGlobalTV$ \\
\bottomrule
\end{tabular}
\end{table}

\bibliographystyle{unsrtnat}
\bibliography{references}

\end{document}